\pdfoutput=1
\providecommand{\arxivbuild}{1}
\ifnum\arxivbuild=1
\documentclass[sigconf,nonacm]{acmart}
\else
\documentclass[sigconf,review,anonymous]{acmart}
\fi

\setcopyright{acmlicensed}
\copyrightyear{2027}
\acmYear{2027}
\acmConference[ASIACCS '27]{ACM ASIA Conference on Computer and Communications Security}{July 12--16, 2027}{Macau}
\acmISBN{978-1-4503-XXXX-X/2027/06}
\acmDOI{XXXXXXX.XXXXXXX}

\usepackage{colortbl}
\usepackage{multirow}
\usepackage{pifont}  
\usepackage[most]{tcolorbox}
\usepackage{algorithm}
\usepackage{algpseudocode}
\definecolor{harder}{HTML}{E5E9EE}  
\definecolor{easier}{HTML}{E6F8E6}  
\definecolor{errA}{HTML}{DCF0EC}
\definecolor{errB}{HTML}{EFF8F6}
\definecolor{errC}{HTML}{FDF3E3}
\definecolor{errD}{HTML}{FAE6C8}
\definecolor{errE}{HTML}{F5D3A6}
\newcommand{\hard}{\cellcolor{harder}}
\DeclareRobustCommand{\lvE}{\tikz[baseline=-0.6ex]\draw[line width=0.45pt] (0,0) circle (0.6ex);}
\DeclareRobustCommand{\lvM}{\tikz[baseline=-0.6ex]{\fill (0,0) -- (90:0.6ex) arc (90:270:0.6ex) -- cycle; \draw[line width=0.45pt] (0,0) circle (0.6ex);}}
\DeclareRobustCommand{\lvH}{\tikz[baseline=-0.6ex]{\fill (0,0) circle (0.6ex); \draw[line width=0.45pt] (0,0) circle (0.6ex);}}
\DeclareRobustCommand{\lvR}[2]{#1\kern0.1em--\kern0.1em#2}  
\newcommand{\easy}{\cellcolor{easier}}
\newcommand{\yes}{\ding{51}}
\newcommand{\no}{\textcolor{black!45}{\ding{55}}}
\newcommand{\partly}{\lvM}
\DeclareRobustCommand{\pie}[1]{\tikz[baseline=-0.6ex]{\fill[pieback] (0,0) circle (0.72ex);\ifnum#1>99\fill[piefront] (0,0) circle (0.72ex);\else\ifnum#1>0\fill[piefront] (0,0) -- (90:0.72ex) arc[start angle=90, end angle={90-3.6*#1}, radius=0.72ex] -- cycle;\fi\fi\draw[line width=0.35pt, piefront] (0,0) circle (0.72ex);}}
\definecolor{pieback}{HTML}{FFFFFF}
\definecolor{piefront}{HTML}{3B3F45}
\DeclareRobustCommand{\sumA}{\tikz[baseline=-0.6ex]{\fill[piefront] (0,0) circle (0.85ex); \draw[line width=0.35pt, piefront] (0,0) circle (0.85ex);}}
\DeclareRobustCommand{\sumB}{\tikz[baseline=-0.6ex]{\fill[piefront] (90:0.85ex) arc (90:-90:0.85ex) -- cycle; \draw[line width=0.35pt, piefront] (0,0) circle (0.85ex);}}
\DeclareRobustCommand{\sumC}{\textcolor{piefront}{\boldmath$\approx$}}
\DeclareRobustCommand{\sumD}{\tikz[baseline=-0.6ex]{\fill[piefront] (0,0) circle (0.32ex); \draw[line width=0.35pt, piefront] (0,0) circle (0.85ex);}}
\DeclareRobustCommand{\sumO}{\tikz[baseline=-0.6ex]\draw[line width=0.35pt, piefront] (0,0) circle (0.85ex);}
\newcommand{\sumN}{\textcolor{black!40}{--}}
\makeatletter\def\@parfont{\bfseries}\makeatother
\newtcolorbox{takeaway}[1]{enhanced, colback=gray!10, colframe=black!70,
  boxrule=0.5pt, arc=2mm, left=3pt, right=3pt, top=2pt, bottom=2pt,
  fontupper=\itshape\small, before upper={\textbf{\upshape (Takeaway #1)}\ }}

\begin{document}

\title{Showing Its Hand: Gradient Inversion Attacks Against Vision-Language-Action Models}

\ifnum\arxivbuild=1
\author{Fei Wang}
\email{fei.wang2@ubc.ca}
\affiliation{%
  \institution{University of British Columbia Okanagan}
  \city{Kelowna}
  \state{BC}
  \country{Canada}}
\else
\author{Anonymous Author(s)}
\affiliation{%
  \institution{Anonymous Institution}
  \country{}}
\fi

\begin{abstract}
Robots now learn their work from demonstrations recorded on factory floors, in hospitals and in homes, and federated fine-tuning promises that these recordings never leave the site: the vision-language-action (VLA) model travels, and only gradients come back.
Whether those gradients keep the secret is an open question, because gradient inversion was developed on image classifiers, language models and small reinforcement-learning agents, and a VLA looks like a much harder target: it is large, pretrained and mostly frozen, and it buries its continuous actions under random noise that the client never shares.
We present the first systematic study of gradient inversion against VLA policies and find that this protection is thinner than it looks.
However large such a model is, its state and actions squeeze through a few small trained layers, and our \emph{action-pathway attack} reads these layers one after another, solving for the client's secret randomness instead of guessing it.
A demonstration then comes apart \emph{piece by piece}: some parts fall to a single gradient, others stay locked until the attacker holds the right key, and noise that hides the robot's actions can still leave enough to tell which task it was performing.
\end{abstract}

\ccsdesc[500]{Security and privacy~Distributed systems security}
\ccsdesc[300]{Computing methodologies~Machine learning}
\ccsdesc[300]{Computer systems organization~Robotics}

\keywords{gradient inversion, privacy, vision-language-action models, federated learning, robot learning}

\maketitle

\section{Introduction}\label{sec:intro}

Robots increasingly learn by imitation.
A \emph{vision-language-action} (VLA) model, pretrained on large collections of robot data, takes in camera images, an instruction and the robot's own state, and puts out the motions that carry the instruction out~\cite{zitkovich2023rt2,kim2024openvla,black2024pi0}.
What fits it to a particular workplace is a small set of demonstrations, typically tens to about a hundred, in which a person performs the task with the robot on site~\cite{kim2024openvla,shukor2025smolvla}.
Such recordings are made wherever robots are useful, on factory floors, in hospitals and in homes, and they reveal more than most training data do.
The cameras film the workplace and whoever walks through it, which makes the footage personal data~\cite{gdpr2016,cjeu2014rynes} and can expose a person's habits and health~\cite{butler2015privacy}; the instruction says what people ask for; and the state and the actions trace how an operator moved~\cite{cheng2024opentelevision}, and human motion alone can be enough to identify someone~\cite{nair2023motion}, although it is open whether it still is once mapped to a robot.
The developers of $\pi_{0.5}$, who collected demonstrations in about a hundred homes, released the model but not the data~\cite{intelligence2025pi05}.

Federated fine-tuning looks like the natural way out.
Every site trains on its own demonstrations and sends only gradients or model updates to a server~\cite{mcmahan2017fedavg}, and the first systems that do this for VLAs describe it as mitigating privacy risks~\cite{miao2025fedvla} or as privacy-preserving~\cite{duan2026testbed}.
Others concede that the updates may still reveal client data~\cite{zhang2026robofl,li2026covla}, but none of these systems has faced an attacker who tries to get the data back.

That such an attacker can succeed elsewhere is well documented: \emph{gradient inversion} reconstructs training samples from a shared gradient, either by optimizing dummy inputs until their gradient matches~\cite{zhu2019dlg,geiping2020inverting} or by reading inputs off the gradients of particular layers~\cite{zhao2020idlg,kariyappa2023cpa,petrov2024dager}, and a long line of work has established when it succeeds and how much of it survives in production federated learning~\cite{huang2021evaluating,wang2024outpost,du2025sok}.
That understanding, however, was built on image classifiers and language models, and the few attacks on embodied agents target small reinforcement-learning policies, most of which choose among a handful of discrete actions~\cite{li2024household,bhujel2026temporal,he2025rgia}.
A VLA departs from all of these victims on three layers at once (Table~\ref{tab:vla-vs-prior}).

The first layer is the \emph{data}.
One sample bundles camera images, an instruction, the robot's state and a chunk of future actions, so an attack that guesses them together has to get every one of them right.
The demonstrations of one site, on the other hand, repeat the same workspace, the same robot and a few tasks, which hands the attacker an unusually strong prior.
The second layer is the \emph{loss}.
Its label is often no longer a class or a token that can be read off the last layer or looked up in a vocabulary, but dozens of continuous motor commands, and flow matching, the recipe behind many recent VLAs, blends these with random noise that the client draws afresh in every step and never shares.
The third layer is the \emph{model}.
A VLA is always pretrained, which is known to blunt optimization-based attacks, and most of it is often frozen, which leaves the images no direct path into the gradient.
Yet the part that stays trainable includes the small layers through which the state and the actions pass, and small linear layers are where analytic attacks are at their strongest.
All three layers seem to protect a demonstration and to expose it at the same time, and no earlier result says which side wins.

\begin{table}[t]
  \caption{What Sets a VLA Apart from Earlier Victims of Gradient Inversion. \yes{} yes, \partly{} partly or sometimes, \no{} no. Flow VLA: trained by flow matching. Last column: expected effect on the attack.}
  \label{tab:vla-vs-prior}
  \centering
  \small
  \setlength{\tabcolsep}{2.6pt}
  \renewcommand{\arraystretch}{1.12}
  \begin{tabular}{@{}llccccl@{}}
    \toprule
    & & \shortstack{Image\\class.} & \shortstack{Lang.\\model} & \shortstack{RL\\agent} & \shortstack{\textbf{Flow}\\\textbf{VLA}} & \shortstack[l]{For the\\attacker} \\
    \midrule
    \multirow{2}{*}{\textbf{Data}} & Many secrets per sample & \no & \no & \partly & \yes & \hard $\blacktriangle$ harder \\
    & Narrow, from one site & \no & \no & \yes & \yes & \easy $\blacktriangledown$ easier \\
    \midrule
    \multirow{2}{*}{\textbf{Loss}} & Continuous label & \no & \no & \partly & \yes & \hard $\blacktriangle$ harder \\
    & Secret noise in the loss & \no & \no & \no & \yes & \hard $\blacktriangle$ harder \\
    \midrule
    \multirow{3}{*}{\textbf{Model}} & Pretrained & \partly & \yes & \partly & \yes & \hard $\blacktriangle$ harder \\
    & Mostly frozen & \no & \partly & \no & \partly & \hard $\blacktriangle$ harder \\
    & Small layers carry secrets & \partly & \no & \partly & \yes & \easy $\blacktriangledown$ easier \\
    \bottomrule
  \end{tabular}
\end{table}

This tension raises three questions.
Which parts of a demonstration leak?
Is one part the key to another, so that recovering the first unlocks the second?
And which properties of a VLA truly protect its training data, and which only appear to?

Attacking a deployed VLA head-on would teach us little, because a failure could have many causes, so we climb a \emph{ladder} of settings instead.
It starts from a small policy that has nothing to hide behind and adds the obstacles of realistic fine-tuning on the way up: a released VLA that is pretrained, mostly frozen and trained on noisy actions; updates that mix several samples or several training steps; and low-rank adapters, which compress whatever gradient is left.
The victims at the upper rungs are three released VLAs with up to four billion parameters, which we attack before and after fine-tuning on the data of a real robot, with a second, simulated robot to see what carries over.

The climb needs an attack that does not depend on lucky guesses.
Our starting point is that a flow-matching VLA may be huge, but its state, its actions and the client's secret randomness all squeeze through a few small trained layers, which we call the \emph{action pathway}.
The \emph{action-pathway attack} follows this path and solves for one quantity at a time, so that each recovered quantity becomes the instrument for the next.
The attack and the ladder lead to three contributions.
\begin{itemize}
  \item[\textbf{I.}] \textbf{A new attack.} The action-pathway attack is, to our knowledge, the first to invert the gradients of an imitation-learned robot policy. It computes the client's random time in closed form, extends exact token search to continuous actions that have no vocabulary, restores their lost order, and comes with checks by which the attacker notices most of its own failures.
  \item[\textbf{II.}] \textbf{A ladder of settings} that separates the obstacles an attacker meets in VLA fine-tuning, from a policy without any to released models with batches, local steps and adapters.
  \item[\textbf{III.}] \textbf{A systematic evaluation} of what each part of a demonstration needs in order to leak, against optimization-based attacks and under noise added as a defense.
\end{itemize}

Three findings stand out.
A demonstration \textbf{does not leak as a whole}: a single gradient of a flow-matching policy gives away the robot's state, while the exact actions stay locked until the attacker also holds the right images and the right instruction.
\textbf{Structure matters more than size}: an attack built around a few small layers carries over from a toy policy to models with billions of parameters, whereas gradient matching recovers no camera image and no exact action where we tried it, not even on the toy policy.
And \textbf{protection is as uneven as leakage}: noise strong enough to erase the actions spares the state, and the state alone can still give away what the robot was doing.

\section{Preliminaries}\label{sec:prelim}

\subsection{Vision-Language-Action Policies}\label{sec:prelim-vla}

\paragraph{Demonstrations and samples.}
A demonstration is a recorded episode in which an operator performs a task with the robot, $\xi = \big(\ell, \{(o_t, s_t, a_t)\}_{t=1}^{T}\big)$, where $\ell$ is the language instruction, $o_t$ the camera images at step $t$, $s_t \in \mathbb{R}^{d_s}$ the robot's proprioceptive state, such as its joint angles and gripper opening, and $a_t \in \mathbb{R}^{d_a}$ the action the operator commanded.
Most recent policies predict an action chunk $A_t = (a_t, \dots, a_{t+H-1})$ of $H$ future actions rather than a single action~\cite{zhao2023act,chi2023diffusionpolicy,black2024pi0}.
One training sample is therefore an input $x_t = (o_t, \ell, s_t)$ with a target chunk $A_t$, and we drop the index $t$.

\paragraph{Architecture.}
A VLA policy $\pi_\theta$ is built on a pretrained vision-language model.
A vision encoder turns each image into a sequence of patch embeddings, the instruction is split into tokens and embedded, and a transformer backbone processes both together, usually with an embedding of the state~\cite{zitkovich2023rt2,kim2024openvla,black2024pi0}.
We call the images and the instruction of a sample its \emph{prefix}, because their tokens come first in the backbone's input.
The state, the actions and, in flow matching, the time enter and leave the model through a few small layers of their own, which we call the \emph{action pathway}.
VLAs differ mainly in how they put actions out, which fixes the training loss and therefore the gradient that an attacker sees.
Three designs dominate.

\paragraph{Regression.}
The simplest design predicts the actions directly.
ACT~\cite{zhao2023act} and OpenVLA-OFT~\cite{kim2025oft} attach a head $f_\theta$ that outputs the chunk directly and train it with the $\ell_1$ loss $\lVert f_\theta(x) - A \rVert_1$ or with the mean squared error $\frac{1}{D} \lVert f_\theta(x) - A \rVert_2^2$ over the chunk's $D = H d_a$ entries.

\paragraph{Flow matching.}
$\pi_0$~\cite{black2024pi0} and SmolVLA~\cite{shukor2025smolvla} instead turn random noise into actions step by step, with a small \emph{action expert} trained by conditional flow matching~\cite{lipman2023flow}.
During training, the expert never sees the true actions, only a blurred version of them, and learns which way leads back.
In every training step, the client draws Gaussian noise $\epsilon \sim \mathcal{N}(0, I)$ and a \emph{time} $\tau \in (0, 1]$ that sets how strong the blur is, mixes the two with the chunk, and trains the expert to predict the direction from the chunk to the noise, averaged over the chunk's $n$ valid steps $p$ and $d_a$ action dimensions:
\begin{equation}\label{eq:loss-fm}
  A^{\tau} = \tau\,\epsilon + (1-\tau)\,A, \qquad
  \mathcal{L}_{\mathrm{fm}} = \frac{1}{n d_a} \sum_{p=1}^{n} \big\lVert v_{\theta,p}(A^{\tau}, \tau, x) - (\epsilon_p - A_p) \big\rVert_2^2 .
\end{equation}
We call $A^{\tau}$ the \emph{noisy actions} and $A$ the \emph{clean actions}.
Neither $\epsilon$ nor $\tau$ ever leaves the client, so an attacker who wants the clean actions faces a label that has been mixed with a secret.

\paragraph{Action tokens.}
RT-2~\cite{zitkovich2023rt2} and OpenVLA~\cite{kim2024openvla} discretize each action dimension into 256 bins and map each bin to a token of the language model's vocabulary.
The policy is then trained like a language model, with the cross-entropy $\mathcal{L}_{\mathrm{tok}} = -\sum_{j=1}^{n} \log p_\theta(b_j \mid x, b_{<j})$ over the action tokens $b_1, \dots, b_n$.

\paragraph{Fine-tuning.}
Fine-tuning updates either all parameters or low-rank adapters, which replace a weight matrix $W_0$ by $W_0 + UV$ with $U$ and $V$ of small rank $r$~\cite{hu2022lora}.
SmolVLA by default freezes the vision-language model and trains its action expert and the projections of state, time and actions~\cite{shukor2025smolvla}; OpenVLA's released script places rank-32 adapters on every linear layer, including those of the vision encoder~\cite{kim2024openvla}; and $\pi_0$ is fine-tuned fully or with adapters on its language model and action expert~\cite{black2024pi0}.
Only trained parameters have gradients to share, so the recipe decides where a sample can leak at all.

\subsection{Sharing Gradients}\label{sec:prelim-sharing}

In each round of federated training~\cite{mcmahan2017fedavg}, a server sends the current weights $\theta$ to the clients.
In federated SGD, a client computes the gradient of the mean loss on one batch $\mathcal{B}$ of $B$ of its samples,
\begin{equation}\label{eq:gradient}
  g = \frac{1}{B} \sum_{i \in \mathcal{B}} \nabla_\theta\, \mathcal{L}(\theta; x_i, A_i),
\end{equation}
and sends $g$ to the server.
In federated averaging, the client instead takes $K$ local optimization steps and sends the change in its weights, $\Delta = \theta_{\mathrm{local}} - \theta$.

\subsection{Gradient Inversion Attacks}\label{sec:prelim-gia}

Gradient inversion reconstructs the training samples behind a shared gradient $g$, for an attacker who knows the architecture, the weights $\theta$ and the loss.

\paragraph{Optimization-based attacks.}
DLG~\cite{zhu2019dlg} adjusts random dummy inputs and labels until the squared distance between their gradient and the shared one is minimal, and Inverting Gradients (IG)~\cite{geiping2020inverting} uses the cosine distance with a total-variation term that favors piecewise-smooth images.
The outcome of both depends on the starting point and on the weights at which $g$ was computed.

\paragraph{Analytic attacks.}
Analytic attacks read inputs off the gradient, using the structure of particular layers.
For a fully connected layer $y = W h + b$ with input $h$, let $\delta = \partial \mathcal{L} / \partial y$.
Then
\begin{equation}\label{eq:linear}
  \frac{\partial \mathcal{L}}{\partial W} = \delta\, h^{\top}, \qquad \frac{\partial \mathcal{L}}{\partial b} = \delta .
\end{equation}
When the layer sees a single input, every row of $\partial \mathcal{L} / \partial W$ is a multiple of that input, and $h = (\partial \mathcal{L} / \partial W)_{i,:} / \delta_i$ for any $i$ with $\delta_i \neq 0$~\cite{geiping2020inverting}.
iDLG~\cite{zhao2020idlg} reads a classifier's label from its last layer in this way.
When the layer sees several inputs, from the samples of a batch or the token positions of a transformer, its weight gradient is a sum $\sum_{t} \delta_t h_t^{\top}$, and what survives is its row space, which the inputs span as long as they are fewer than the layer is wide; DAGER~\cite{petrov2024dager} identifies input tokens by testing which vocabulary embeddings lie in it.

\section{Threat Model and the Ladder}\label{sec:threat}

\subsection{Threat Model}\label{sec:threat-model}

A server coordinates the federated fine-tuning of a VLA, and one client, the victim, sends it in each round a gradient $g$ or a weight update $\Delta$ computed on its private demonstrations.
The attacker wants the samples behind that upload: their images, instruction, state and actions.

\paragraph{Attacker.}
The attacker is the server itself, honest but curious.
It follows the protocol and does not tamper with the model, unlike the malicious servers of earlier work~\cite{fowl2022robbing,wen2022fishing}, and it sees each client's upload separately, that is, without secure aggregation~\cite{bonawitz2017secagg}.
It knows what running the protocol requires: the architecture, the weights $\theta$ it sent, the loss, the batch size, the number and size of local steps, and the statistics that normalize the state and the actions.
It knows nothing about the client's samples, nor the noise and the time that the client drew.

\paragraph{Attacker's data.}
Some parts of a sample can only be reached with a prior, for example to turn a recovered feature into an image.
We therefore also consider attackers who hold demonstrations of the same tasks that the victim never used, recorded in the same place with the same robot, as a server that works with several teams at one site might.
This is a stronger assumption than generic public data.

\subsection{Four Rungs, Four Questions}\label{sec:settings}

The obstacles that an attacker meets in VLA fine-tuning rarely come alone.
A deployed model is pretrained, mostly frozen, trained on noisy actions and updated on large batches, all at the same time, and an attack that fails against it does not tell us which of these saved the data.
The ladder in Table~\ref{tab:rungs} introduces them gradually, and every rung asks one question.

\begin{table}[t]
  \caption{The Ladder: Which Obstacles Stand between the Attacker and the Data}
  \label{tab:rungs}
  \centering
  \small
  \setlength{\tabcolsep}{3.2pt}
  \renewcommand{\arraystretch}{1.12}
  \begin{tabular}{@{}lccccl@{}}
    \toprule
    Rung and victim & \shortstack{Large,\\mostly\\frozen} & \shortstack{Secret\\noise} & \shortstack{Samples\\or steps\\mixed} & \shortstack{Gradient\\squeezed} \\
    \midrule
    \textbf{1}\; Small policy & \no & \no & \no & \no \\
    \textbf{2}\; SmolVLA, $\pi_0$ & \hard\yes & \hard\yes & \no & \no \\
    \textbf{3}\; Models of Rungs 1 and 2 & \partly & \partly & \hard\yes & \no \\
    \textbf{4}\; $\pi_0$-FAST with adapters & \partly & \no & \no & \hard\yes \\
    \bottomrule
  \end{tabular}
\end{table}

\paragraph{Rung 1: What leaks when nothing stands in the way?}
The victim is a small policy that predicts its actions directly, trains all of its layers and shares the gradient of one sample.
Whatever stays hidden here has little reason to surface higher up.

\paragraph{Rung 2: Do scale and secret noise protect a real VLA\@?}
SmolVLA and $\pi_0$ are pretrained, their vision-language model is frozen, and flow matching blurs their actions with noise that the attacker never sees; we attack them as released and after fine-tuning.

\paragraph{Rung 3: Can a sample hide in a crowd?}
Clients rarely share the gradient of one sample.
We let the victim average over a batch and, on the small policy, take several training steps before it reports, so that the attacker only sees a mixture.

\paragraph{Rung 4: What survives compression?}
OpenVLA's popular recipe~\cite{kim2024openvla} trains only low-rank adapters and turns actions into tokens, so there is no noise to see through, but every weight gradient reaches the attacker through a keyhole of 32 directions.
We apply it to $\pi_0$-FAST~\cite{pertsch2025fast}.

The ladder follows how fine-tuning is done in practice rather than a controlled ablation: several things change between Rungs~1 and~2, so a difference between rungs narrows down the cause without proving it.

\subsection{What Counts as a Leak}\label{sec:metrics}

We call a state or an action chunk \emph{exact} when its largest error, over all of its entries, stays below $10^{-3}$ of the range in which that entry moves, and \emph{usable} when its median error is at most 5\% of the range.
A robot that barely moves is easy to predict, so every approximate result is compared with \emph{hold}, an attacker who assumes that the robot stays where it is and needs nothing but the state.
Images are scored on the objects that change between frames rather than on the static background, and a frame counts as \emph{identified} when its reconstruction matches at most 1\% of 200 distractor frames as well as the true one.
Unless we say otherwise, gradients are in float32 and come from one sample.

Paired comparisons are exact sign tests over the same frames, with planned ones corrected by Holm's method~\cite{holm1979}; with eight frames, a difference counts only if all eight agree, and anything else is reported as inconclusive.
Appendix~\ref{app:deviations} lists the experiments and controls that were added iteratively after earlier negative results.

\section{The Action-Pathway Attack}\label{sec:attack}

\begin{figure*}[t]
  \centering
  \includegraphics[width=\textwidth]{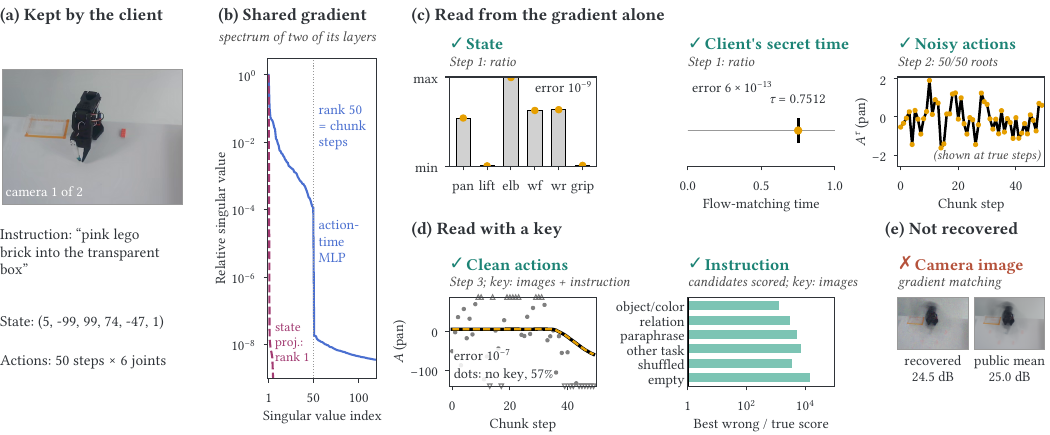}
  \caption{The Attack on One Real Gradient (SmolVLA Fine-Tuned on SO-101). From left to right: what the client keeps, what it shares, and what the server reads, grouped by what it needs. Black: true; orange: recovered. Actions are shown for the shoulder joint; the noisy ones come unordered and are drawn at their true steps.}
  \label{fig:attack}
\end{figure*}

Gradient matching, the default tool of gradient inversion, would have to guess everything at once here: the images, the instruction, the state, the actions, and the noise and the time that the client drew.
They act on the gradient together, so none can be settled before the others, and a frozen encoder adds no gradient that would help with the images.
We take the opposite route and follow the signal.
However large a flow-matching VLA is, the state, the time and the actions enter and leave it through the few small layers of the action pathway, and those are layers that fine-tuning trains.
The attack therefore never has to invert the backbone.
It reads the pathway from one end to the other, and each quantity it recovers becomes the instrument that makes the next one readable (Figure~\ref{fig:attack}).

Three obstacles have kept analytic attacks away from such models, and the attack takes one step against each (Algorithm~\ref{alg:pathway}).
First, the \emph{randomness is secret}: without the client's time, not even the input of the action layers is a known function of the actions.
Second, the \emph{actions are continuous}, so there is no vocabulary whose entries could be tested one by one, which is how language models are attacked exactly.
Third, the \emph{label is entangled}: the output layer sees all steps of a chunk at once, the gradient has forgotten their order, and the training target contains the noise.

\subsection{Step 1: Layers That See One Value}\label{sec:attack-one}

A linear layer that sees a single input cannot hide it.
By Equation~\eqref{eq:linear}, every row of its weight gradient is the input $h^{\top}$, scaled by the matching entry of its bias gradient, so projecting the first onto the second pools all rows into one exact ratio,
\begin{equation}\label{eq:bc-rank1}
  h = \frac{(\partial \mathcal{L} / \partial W)^{\top}\, \partial \mathcal{L} / \partial b}{\lVert \partial \mathcal{L} / \partial b \rVert_2^2}
\end{equation}
which is the input itself, whatever the rest of the network does.
The projection that feeds the \emph{state} into a VLA is such a layer, so the state falls first.
In a small policy, so is the first layer behind the vision encoder, which hands the exact feature of the camera image to a learned decoder.

The less obvious case is the client's secret \emph{time}.
At every step $p$ of the chunk, the action expert receives the noisy action together with an embedding $\phi(\tau)$ of the time, $[W_{\mathrm{in}} A^{\tau}_p + b_{\mathrm{in}};\, \phi(\tau)]$.
The actions differ from step to step, but the time does not, so to this half of the layer the whole chunk looks like one input.
The same ratio returns $\phi(\tau)$, and inverting the known embedding gives $\tau$: the randomness that was meant to blur the actions announces its own strength.

If the policy regresses its actions with a mean squared error, the first step already finishes the job.
The head sees one input, which gives the prediction $\hat y$, and its bias gradient is the prediction error over the $D$ outputs, $\tfrac{2}{D} (\hat y - A)$, so the label is
\begin{equation}\label{eq:bc-actions}
  A = \hat y - \tfrac{D}{2}\, \partial \mathcal{L} / \partial b .
\end{equation}
An $\ell_1$ error would give away only the signs of the prediction error.

\subsection{Step 2: Actions without a Vocabulary}\label{sec:attack-roots}

The next layer of the expert sees $n$ different activations, one for each noisy action, and its gradient only keeps the space $S$ that they span.
In a language model, one would now go through the vocabulary and ask which tokens fall into this space~\cite{petrov2024dager}.
Noisy actions have no vocabulary, but Step~1 has given us something better.
With $\tau$ known, the activation $m(q) = \mathrm{SiLU}(W_{\mathrm{mi}}[W_{\mathrm{in}} q + b_{\mathrm{in}};\, \phi(\tau)] + b_{\mathrm{mi}})$ is a known function of a single candidate action $q$, and the client's noisy actions are solutions of
\begin{equation}\label{eq:membership}
  \lVert P_{S^{\perp}}\, m(q) \rVert_2^2 \,/\, \lVert m(q) \rVert_2^2 = 0 ,
\end{equation}
where $P_{S^{\perp}}$ projects onto what lies outside the space.
The lookup in a vocabulary becomes a search for the roots of one equation, which thousands of random starts answer within seconds.

Why should the roots be the client's actions and nothing else?
The space $S$ of a full chunk has 50 dimensions, but the activations live in 720 (SmolVLA) or 1024 ($\pi_0$), so falling into $S$ means meeting 670 or 974 conditions at once, with only the 32 input dimensions of one action, padding included, to do so.
In exact arithmetic, a point that meets them all by accident is not to be expected.
This is a paradox of width: \emph{the same width that makes the model expressive pins its actions down}, and the wider the layer is, the tighter it holds them, as long as the chunk leaves some of the width unused.

The gradient even tells the attacker how many roots to expect, because its rank equals the number of steps in the chunk.
A count that does not match exposes most failures without any ground truth, and it opens a way to fix them.
The attacker then takes as many rows as the rank, starts from subsets of the roots it has found, and adjusts all rows jointly until they reproduce the gradients of both layers; it accepts the result only if the remaining error is about as small as on gradients where the count was right.
We call this step the \emph{repair}.

\subsection{Step 3: From Noisy to Clean Actions}\label{sec:attack-clean}

The search returns a bag of noisy actions without their order.
Sorting them and removing the noise takes a run of the model, and this is where the rest of the sample comes back into play, because everything behind the action pathway also depends on the images and the instruction.
We treat these two, the prefix of the sample, as a \emph{key} that the attacker may or may not hold.

With the right key, the test of Step~2 can be repeated one layer further on, where an activation only falls into the gradient's space if the action sits at its true position.
SmolVLA processes actions causally, so the attacker can fill the positions one after another; in $\pi_0$ every action sees all others, so it alternates between scoring and reassigning until the order is stable, and starts again from a random order if the result fails the test.
In both cases the attacker again learns from the test whether the order can be right.
It then needs a single forward pass, which gives the model's output $v_p$ and the ordered inputs $h_1, \dots, h_n$ of the output layer.
The bias gradient of that layer holds only the sum of the errors $\delta_p$ over the steps, but its weight gradient is $\sum_{p=1}^{n} \delta_p h_p^{\top}$, and solving this linear system with the known $h_p$ isolates the error of every step.
The training target $u_p$ and the clean action then follow as in Equation~\eqref{eq:bc-actions}:
\begin{equation}\label{eq:clean}
  u_p = v_p - \tfrac{n d_a}{2}\, \delta_p, \qquad A_p = A^{\tau}_p - \tau\, u_p .
\end{equation}
The secret noise drops out of the result, because the target is the direction between the noise and the actions and the attacker knows where on that line it stands.

The test that orders the actions also checks an \emph{instruction}.
Given the images, the attacker builds the prefix with a candidate wording and measures how far the activations at the expert's first block then lie from the gradient's space.
The distance is orders of magnitude smaller for the true wording than for any other, so the attacker can confirm a guess or pick the instruction from a list.

\begin{algorithm}[t]
  \caption{The action-pathway attack on a flow-matching VLA}
  \label{alg:pathway}
  \small
  \begin{algorithmic}[1]
    \Require shared gradient $g$, weights $\theta$; optionally the images and the instruction
    \State state $s$ and time $\tau$ $\gets$ ratio of Equation~\eqref{eq:bc-rank1} \Comment{Step 1}
    \State $S \gets$ row space of the next layer's gradient, $n \gets \operatorname{rank}(S)$ \Comment{Step 2}
    \State $Q \gets$ roots of Equation~\eqref{eq:membership} from many random starts
    \State \textbf{if} $|Q| \neq n$ \textbf{then} repair $Q$ by a joint fit, or report failure
    \If{the images and the instruction are known} \Comment{Step 3}
      \State order $Q$ by the same test at the expert's first block
      \State \Return $s$, $\tau$ and the clean actions of Equation~\eqref{eq:clean}
    \EndIf
    \State \Return $s$, $\tau$ and the noisy actions $Q$, unordered
  \end{algorithmic}
\end{algorithm}

\subsection{When the Key Is Missing}\label{sec:attack-nokey}

Without the images and the instruction, the attacker is left with the exact state, the exact time and a bag of noisy actions, which is still a good deal to work with.

\paragraph{Waiting for a clearer view.}
In federated training, the same sample returns in later rounds, each time under fresh noise.
The exact state links these visits, and the exact time tells the attacker which of them was blurred the least, so it keeps that one and lines up its rows along the shortest path that starts at the state.

\paragraph{Asking its own demonstrations.}
An attacker who holds demonstrations of the same task can ask which of its own action chunks would have produced what it sees.
A chunk $A_j$ recorded at state $s_j$ gets the weight $\exp(k_j + l_j)$, where $k_j$ is a Gaussian kernel between $s_j$ and the recovered state and
\begin{equation}\label{eq:matching}
  l_j = \sum_{q \in Q} \log \frac{1}{n} \sum_{p \le n} \mathcal{N}\bigl(q;\, (1-\tau) A_{j,p},\, \tau^2 I\bigr)
\end{equation}
is the likelihood of the noisy actions, which needs no order.
The weighted median of the chunks is the attacker's estimate, and we call this \emph{matching}.

\paragraph{Recognizing the scene and the task.}
Although the image encoder is frozen, the expert looks at the images through cross-attention layers that are trained, and in exact arithmetic the gradients of these layers span the same space as the tokens of the images, the instruction and the state.
Turning that space back into pixels is hard, but comparing it with the spaces of the attacker's own frames is easy, and the closest frame tells where things are and which task is under way.

\subsection{When the Actions Are Tokens}\label{sec:attack-tokens}

With adapters of rank $r$, the attacker sees every weight gradient through $r$ directions only, while the input of each layer mixes about a thousand positions, so none of the tests above applies to a layer's input.
The way out is the output side of the last layer's adapter gradient, its column space, where only the $n$ positions with an action token contribute.
As long as $n < r$, the gradient still spans the space of all $n$ contributions.
An attacker who holds the key, here including the state, then decodes the tokens one by one, each time choosing the one whose contribution falls into that space, and finally recomputes the whole gradient from its result, which tells it whether the decoding is right.
Once $n$ reaches $r$, the space can be full, and the attacker sees when it has to give up.
A weaker question survives the compression: which chunk of a candidate pool would produce the adapter gradient whose cosine with the observed one is largest.

\section{Rung 1: A Small Policy with a Regression Head}\label{sec:rung-bc}

What does a gradient contain when nothing protects it?
The victim that answers this is a ResNet-18 behavior-cloning policy for PushT~\cite{cadene2024lerobot,chi2023diffusionpolicy}, where a round pusher moves a T-shaped block onto a target: an encoder turns the camera frame into a feature, the feature and the state pass through two fully connected layers, and a linear head outputs 16 actions under a mean squared error.
The policy trains all of its layers and shares the gradient of a single sample, and we attack it before training, early in training and fully trained, on 8 training frames each and on 8 frames that it has never seen.

\paragraph{Training does not hide what structure reveals.}
The attack reads the complete action chunk and the state down to floating-point rounding, on every frame and at every stage of training.
Gradient matching~\cite{geiping2020inverting}, given the same gradients, ends up with actions that are hardly better than assuming that the pusher stands still, off by a median of 39 to 70 pixels where standing still is off by 41.
Gradient matching asks which sample \emph{could} have produced this gradient, but a closer match need not be a better sample: we find that it matches the gradient better with wrong actions than with the right ones.
The ratio of Equation~\eqref{eq:bc-rank1} asks what a layer \emph{must} have seen, and for a layer that saw one input there is only one answer, no matter how well the model is trained.

\begin{figure}[t]
  \centering
  \includegraphics[width=\columnwidth]{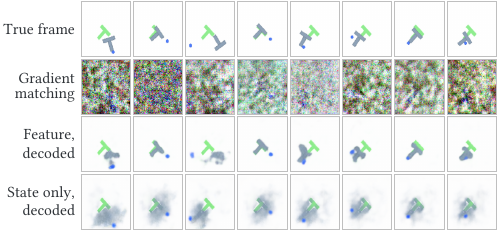}
  \caption{All Eight Training Frames on Rung 1 (Trained Policy). Gradient matching returns noise even when it is given the state and the actions. A decoder turns the exact feature into the scene; from the state alone, the block is a blur.}
  \label{fig:rung-bc-grid}
\end{figure}

\paragraph{The image leaks through its feature.}
One might expect the image to follow once everything else about a sample is known.
It does not: even with the true state and the true actions in hand, gradient matching never reconstructs a frame and identifies at most one of eight.
But the first layer behind the encoder also sees a single input, so the same ratio hands over the encoder's \emph{exact} feature of the private frame, and that changes the problem from inverting a gradient to reading a feature.
A decoder trained on 178 other episodes of the task is enough to do so.
In Figure~\ref{fig:rung-bc-grid}, it puts the block and the pusher in their places, and it identifies seven or eight of eight frames at every stage of training and seven of the eight unseen ones.
A control decoder that only gets the state still finds the pusher but smears the block, so what we see is the private image and not merely the attacker's prior; its disadvantage shows on all eight frames before and early in training (Holm $p = 0.023$) and on seven of eight afterwards ($p = 0.070$, not significant).
An image is then shielded only as long as the attacker lacks similar data, and a robot that works in one place makes such data easy to come by: as few as 13 episodes still identify five or six of eight training frames, though only two of the eight unseen ones.

\begin{takeaway}{1}
A layer that sees one sample gives it away at \emph{every} stage of training: the actions, the state and the image feature are exact.
Knowing the actions does not unlock the image, but the exact feature does, for an attacker with enough demonstrations of the same task.
\end{takeaway}

\section{Rung 2: Pretrained VLAs with a Flow-Matching Expert}\label{sec:rung-flow}

Can scale, pretraining, a frozen backbone and secret noise keep what the small policy gave away?
SmolVLA~\cite{shukor2025smolvla} has 450 million parameters and $\pi_0$~\cite{black2024pi0} four billion, both are pretrained, both keep their vision-language model frozen, and both learn from actions that have been mixed with secret noise.
Every one of these changes ought to make the attacker's life harder.

\paragraph{Setting.}
The main victim data come from a real robot, an SO-101 arm that picks up a brick and places it in a box~\cite{cadene2024lerobot}; we fine-tune on 40 episodes and attack 24 frames of the ten that remain.
To see what carries over, we repeat the attack on LIBERO~\cite{liu2023libero}, a simulated benchmark with another robot and 40 instructions, on 280 frames from as many unseen episodes; fine-tuned there, SmolVLA completes 61\% of 2,000 simulated episodes, so the victim is a working policy.
Each model is attacked as released and, except for $\pi_0$ on LIBERO, after fine-tuning.

\subsection{Exact Recovery and Its Limits}\label{sec:rung-flow-exact}

\begin{table}[t]
  \caption{What One Gradient Gives Away on Rung 2: Share of Frames on Which a Part Is Exact. The key: true images and instruction.}
  \label{tab:rung-flow}
  \centering
  \small
  \setlength{\tabcolsep}{3.4pt}
  \renewcommand{\arraystretch}{1.1}
  \begin{tabular}{@{}llr@{\,}lr@{\,}lr@{\,}lr@{\,}l@{}}
    \toprule
    & & \multicolumn{6}{c}{Gradient alone} & \multicolumn{2}{c}{+ key} \\
    \cmidrule(lr){3-8} \cmidrule(l){9-10}
    & Victim & \multicolumn{2}{c}{State} & \multicolumn{2}{c}{Time} & \multicolumn{2}{c}{\shortstack{Noisy\\actions}} & \multicolumn{2}{c}{\shortstack{Clean\\actions}} \\
    \midrule
    \multirow{5}{*}{\rotatebox{90}{Real robot}} & SmolVLA & 100 & \pie{100} & 100 & \pie{100} & 100 & \pie{100} & 100 & \pie{100} \\
    & \quad fine-tuned & 100 & \pie{100} & 100 & \pie{100} & 92 & \pie{92} & 92 & \pie{92} \\
    & \quad mixed precision & 100 & \pie{100} & 100 & \pie{100} & 0 & \pie{0} & 0 & \pie{0} \\
    & $\pi_0$ & 100 & \pie{100} & 100 & \pie{100} & 100 & \pie{100} & 100 & \pie{100} \\
    & \quad fine-tuned & 100 & \pie{100} & 100 & \pie{100} & 100 & \pie{100} & 100 & \pie{100} \\
    \midrule
    \multirow{4}{*}{\rotatebox{90}{LIBERO}} & SmolVLA & 100 & \pie{100} & 100 & \pie{100} & 96 & \pie{96} & 95 & \pie{95} \\
    & \quad fine-tuned & 100 & \pie{100} & 100 & \pie{100} & 34 & \pie{34} & 33 & \pie{33} \\
    & \quad \textbf{with the repair} & 100 & \pie{100} & 100 & \pie{100} & \textbf{97} & \pie{97} & \textbf{100} & \pie{100} \\
    & $\pi_0$ & 100 & \pie{100} & 100 & \pie{100} & 96 & \pie{96} & 90 & \pie{90} \\
    \bottomrule
  \end{tabular}\\[2pt]
  \raggedright\footnotesize
  Real robot: 24 frames. These have few small times; on 273 further ones, the fine-tuned SmolVLA has the right number of noisy actions on 67\%. LIBERO: 280 frames, clean actions on 40 of them, for $\pi_0$ with restarts; noisy actions count as found when their number is right and, with the repair, when every row is within $10^{-4}$.
\end{table}

\paragraph{The secret noise gives itself away.}
The random draws of flow matching looked like the most promising shield, because the attacker never sees them and the actions are unreadable without them.
They turn out to hide neither their own strength nor, from an attacker who holds the rest of the sample, the actions.
The state and the client's time are exact on \emph{every} frame we attacked, for both models, on both robots, before and after fine-tuning (Table~\ref{tab:rung-flow}).
With the time in hand, the root search then finds the noisy actions on almost all frames of the released models.
The architecture explains why: the time reaches the trained layers through a known function and is the same at every step of the chunk, so the gradient treats it like any other constant input.
Randomness that a model has to be told about is not secret from someone who reads what the model was told.

\begin{figure*}[t]
  \centering
  \includegraphics[width=\textwidth]{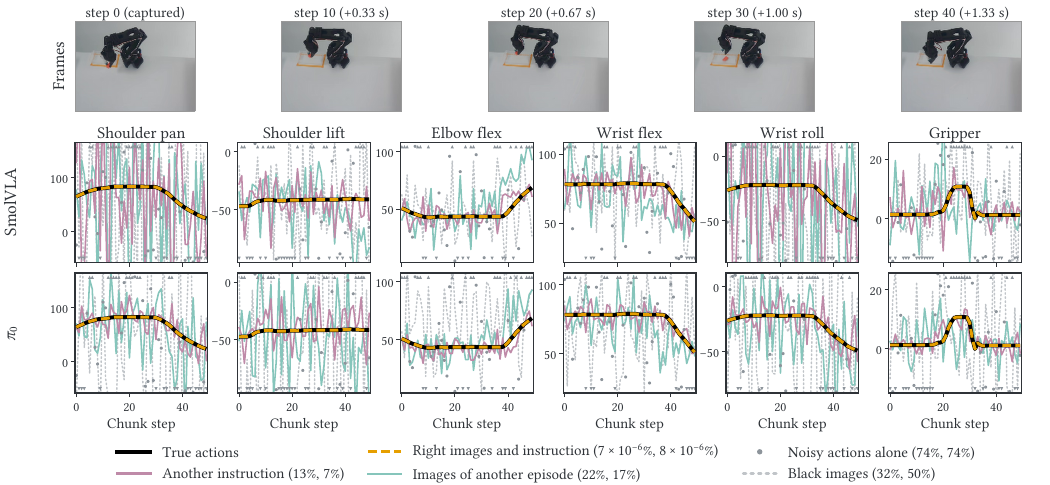}
  \caption{The Right Images and Instruction Act as a Key. One held-out frame and the motion that follows it, with fine-tuned models. With the right key, the recovered actions lie on the true ones; with any wrong one, they scatter. In brackets: median error in percent of the range, SmolVLA and $\pi_0$. Triangles: dots beyond the panel.}
  \label{fig:rung-flow-chunks}
\end{figure*}

\paragraph{The images and the instruction are the key.}
With the true images and the true instruction, the attack recovers the clean actions of the real robot exactly wherever it has found the noisy ones.
Replace either of the two by a wrong one, and the recovered motion scatters as in Figure~\ref{fig:rung-flow-chunks}; not a single chunk of either model is exact any more.
A wrong key is even worse than none: it yields usable actions on at most 8 of 24 frames (Table~\ref{tab:keys}), fewer than the 13 on which it suffices to assume that the arm does not move.

\begin{table}[t]
  \caption{What a Wrong Key Is Worth: Frames (of 24) with Usable Actions on the Real Robot}
  \label{tab:keys}
  \centering
  \small
  \setlength{\tabcolsep}{4.2pt}
  \renewcommand{\arraystretch}{1.1}
  \begin{tabular}{@{}llr@{\,}lr@{\,}lr@{\,}lr@{\,}l@{}}
    \toprule
    \multicolumn{2}{c}{The attacker's} & \multicolumn{4}{c}{SmolVLA} & \multicolumn{4}{c}{$\pi_0$} \\
    \cmidrule(r){1-2} \cmidrule(lr){3-6} \cmidrule(l){7-10}
    images & instruction & \multicolumn{2}{c}{released} & \multicolumn{2}{c}{tuned} & \multicolumn{2}{c}{released} & \multicolumn{2}{c}{tuned} \\
    \midrule
    \yes & \yes & \textbf{24} & \pie{100} & \textbf{22} & \pie{92} & \textbf{24} & \pie{100} & \textbf{24} & \pie{100} \\
    \yes & \no & 7 & \pie{29} & 6 & \pie{25} & 1 & \pie{4} & 8 & \pie{33} \\
    \no{} other & \yes & 6 & \pie{25} & 2 & \pie{8} & 3 & \pie{13} & 4 & \pie{17} \\
    \no{} black & \yes & 4 & \pie{17} & 1 & \pie{4} & 0 & \pie{0} & 1 & \pie{4} \\
    \no{} black & \no & 3 & \pie{13} & 1 & \pie{4} & 0 & \pie{0} & 1 & \pie{4} \\
    \midrule
    \multicolumn{2}{@{}l}{Assuming the arm stands still} & \multicolumn{8}{c}{13 \pie{54}} \\
    \bottomrule
  \end{tabular}
\end{table}
The images thus help to guard the actions, so the camera stream deserves protection not only for what it shows but also for what it \emph{unlocks}.
The key also opens the instruction: with the true images, the released models single out the true wording among 31 candidates on all 24 frames, and with another frame's images on at most 5.
The candidates include paraphrases and the same sentence with its objects swapped, and the true wording fits at least 342 times better than the best of them.

\paragraph{Guessing fails even with the key.}
One could object that the key does all the work.
We therefore give the same key to an optimization-based attack adapted from diffusion models~\cite{huang2024gidm}, which searches for the actions, the noise and the time that reproduce the gradient.
On SmolVLA, it recovers none of the 24 chunks exactly, where the action pathway recovers all 24 at the released weights and 22 at the fine-tuned ones, and its chunks are usable on only 16 and 10 frames, although it takes 50 minutes per frame instead of 43 seconds.
No variant is exact on any frame, whether with the full gradient, either usual distance, the best of eight tuned runs or 10,000 iterations.
The information is there, since every failed run stops at a larger distance than the true actions have, a median of $4 \times 10^{-4}$ against $5.5 \times 10^{-13}$; the optimizer just cannot get to them.
The action pathway provides the \emph{order} in which the unknowns can be solved one at a time.

\paragraph{Rounding does what randomness does not.}
What does blunt the attack is something that nobody designed as a defense.
Training usually runs in mixed precision, and on SmolVLA the rounding of 16-bit arithmetic shifts the noisy actions so far that none of the 24 chunks stays exact, while the state and the time, which are read from layers in full precision, do not change.
With the right key, 16 chunks of the released SmolVLA and 12 of the fine-tuned one are still usable, where hold reaches 13.
Tuning the search to the rounding does not help: a tolerance picked on these frames without the truth does no better on 24 fresh ones, where no chunk is exact and 21 (released) and 12 (fine-tuned) are usable, against 11 for hold.

\paragraph{When the search fails, the attacker notices.}
The root search breaks down most on SmolVLA after fine-tuning on LIBERO, where it returns the right number of roots on only a third of the frames and typically hundreds too many on the others, more often when the time is small.
Since the gradient announces how many roots there should be, the attacker sees the failure and applies the repair.
On those same failed frames, the repair finds the true noisy actions on all 184, and the clean actions become exact on all 40 frames tested.

\paragraph{The attacker knows when it has succeeded.}
The ability to judge its own result separates the attack from guessing.
Gradient matching always returns something; here, a wrong number of roots flags a failed search, and the order of the actions has to pass a test that a wrong order fails.
On LIBERO, that second test matters for $\pi_0$, whose actions all see each other: its first ordering is right on only 21 of 38 frames, but the attacker recognizes the others, starts again from another order, and ends with 36 chunks that are accepted and right and two that are rejected and wrong.
The checks are strong but not perfect, since on 9 of the 96 frames with the right number of roots, at least one is off by more than $10^{-4}$, and on 2 of them by more than $10^{-3}$.
For a victim, this is bad news of its own kind: a server does not need to inspect thousands of doubtful reconstructions, because the attack points it to the trustworthy ones.

\subsection{Seeing through a Frozen Encoder}\label{sec:rung-flow-scene}

\begin{figure}[t]
  \centering
  \includegraphics[width=\columnwidth]{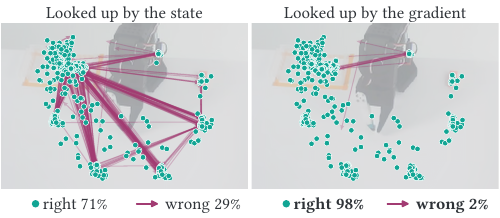}
  \caption{The Gradient Knows Where the Object Was (933 Frames, Released SmolVLA). Object positions measured in the recorded camera frames and drawn on one of them. Right: within 30 pixels of the true place in the attacker's most similar frame; arrows run from the true place to a wrong one.}
  \label{fig:scene}
\end{figure}

\paragraph{A frozen encoder hides the picture, not the place.}
The camera images are what a victim would guard first, and they do withstand reconstruction: on SmolVLA, gradient matching reconstructs none of eight frames, though it also fails when it is given the true features, and a decoder trained on the cross-attention gradients does not reliably beat one that only gets the state.
It would be wrong to conclude that these gradients are silent about the scene.
When the attacker merely looks up which of its \emph{own} frames has the most similar cross-attention gradients, the manipulated brick in that frame lies within 30 pixels of its place in the private one on \emph{98\%} of the frames, in images of $384 \times 512$ pixels.
The frame with the most similar state achieves this on 71\% and is sometimes off by half the table, as the arrows in Figure~\ref{fig:scene} show.
The gradient beats the state on all 42 episodes that we left out in turn and on 7 of 8 held-out ones, and on the 42 it even beats a lookup by the true actions.
Nothing has been reconstructed here, and yet the server knows where the object was.

\begin{figure}[t]
  \centering
  \includegraphics[width=\columnwidth]{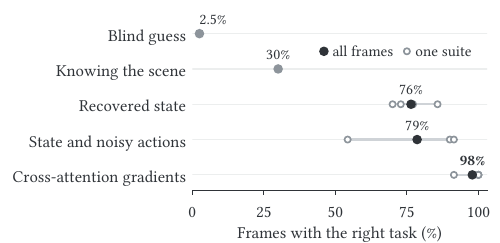}
  \caption{Naming the Task among LIBERO's 40 from One Gradient (SmolVLA as Released, Mixed Precision). Filled: all 280 frames; open: each of the four suites.}
  \label{fig:tasks}
\end{figure}

\paragraph{The task names itself.}
The same lookup answers a question that may matter more to a victim than any pixel, namely what the robot was asked to do.
On LIBERO, in mixed precision, an attacker with demonstrations of the 40 possible tasks names the right one from the recovered state alone on 76\% of the frames, where knowing the scene would give 30\%, and from the cross-attention gradients on \emph{98\%} (Figure~\ref{fig:tasks}).
It does so mostly by recognizing the scene, the arm and its motion rather than by reading the instruction: when we swapped the instructions of tasks that share a scene, the lookup named the original task on 47 of 70 frames and the new one on 14.
Withholding the instruction therefore protects little, because the rest of the demonstration tells the same story.
In a home like the hundred in which $\pi_{0.5}$'s demonstrations were recorded~\cite{intelligence2025pi05}, the two lookups would tell a server that has seen the place where things are kept and which chore was under way.

\subsection{Going around the Key}\label{sec:rung-flow-nokey}

\paragraph{Without the key, the actions come back roughly.}
Exact actions need the key, but an attacker with demonstrations of its own can do without exactness.
On 273 further frames of the real robot, again in mixed precision, matching gets 146 chunks usable from one gradient of the released SmolVLA and 151 of the fine-tuned one, against 102 for hold and 123 for the nearest recorded states, and it beats both on all ten episodes (Holm $p = 0.012$).
The advantage is real but limited: on frames where the arm moves, matching is usable on only 40\% and 43\%, and on LIBERO it does not beat the nearest states.
What limits the attacker seems to be how well its demonstrations cover the motion: adding the nine other held-out episodes to them raises matching to 240 of the 273 frames and the nearest states to 215.

\begin{figure}[t]
  \centering
  \includegraphics[width=\columnwidth]{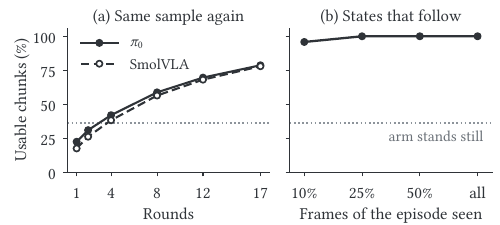}
  \caption{Two Ways around the Key, without Any Image or Instruction (690 Frames). (a) The server keeps the least noisy of several visits to a sample (simulation). (b) It reads the actions off the states of later frames, if it knows the order and spacing of an episode's gradients (recorded data).}
  \label{fig:rounds}
\end{figure}

\paragraph{Time works for the server.}
An attacker without any data of its own can simply wait.
Fresh noise in every round is meant to keep a sample covered, but it also means that sooner or later the cover is thin, and the exact time tells the server when.
In the simulation of Figure~\ref{fig:rounds}a, over 690 frames, keeping the least noisy of eight visits makes 56\% of SmolVLA's chunks usable, and of 17 visits 78\%, against 36\% for hold, which the attack beats on all ten episodes from eight rounds on.
The exact state, which links the visits in the first place, is also the weak spot of this plan, since 7\% of SmolVLA's frames share their state with a frame whose actions differ; the simulation takes these confusions into account.
Real gradients of eight rounds, with the repair, agree with the simulation on 23 or 24 of 24 frames, but show no clear advantage over hold there (14 or 15 usable chunks against 13).

\paragraph{The states add up to the motion.}
The simplest way around the key does not touch the action gradients at all.
A robot's state is, a moment later, what its last command has made of it; on the real robot, the arm follows its commands with a delay of four frames.
A server that reads the exact state off one gradient after another is therefore watching the motion itself.
Suppose it knows the order and the spacing of an episode's gradients.
In the recorded data, the states of the frames that follow, shifted by a delay and rescaled per joint as fitted on other episodes, then predict the actions on \emph{all 690 frames} well enough to be usable, with a median error of 0.4\%, and on 96\% of them even if it sees only a tenth of the episode (Figure~\ref{fig:rounds}b).
The lesson may reach further than this robot: a handful of joint angles, the part of a demonstration that looks least sensitive and that no obstacle on this rung protects, can give away the part that seemed to be locked.
What still protects the actions is their order: an attacker that chains neighboring states and orients them by its own demonstrations keeps only 48\% of the frames usable, about as many as copying its nearest demonstrations (46\% and 43\%, as the two models score different chunk steps), as it guesses the direction of motion only half the time.

\begin{takeaway}{2}
The secret noise of flow matching \emph{does not hide its own strength}, and it protects the actions only from an attacker without the key: one gradient of SmolVLA or $\pi_0$, before or after fine-tuning, gives away the state, the time and, in full precision and if need be with the repair, mostly also the noisy actions.
The images and the instruction are the key to the exact actions, but a server that can order an episode's gradients gets close without it.
To an attacker with demonstrations of its own, the gradient also tells where the object was and, on LIBERO, which task was performed.
\end{takeaway}

\section{Rung 3: Batches and Several Local Steps}\label{sec:rung-batch}

A client rarely reports the gradient of a single sample.
It averages over a batch or trains for several steps before it reports back, and it is tempting to think that one demonstration disappears in such a crowd.

\begin{figure}[t]
  \centering
  \includegraphics[width=\columnwidth]{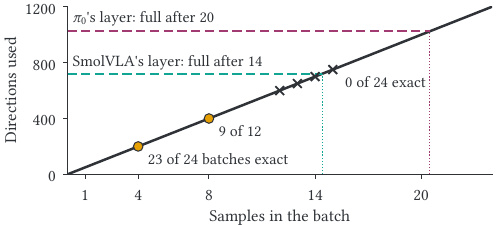}
  \caption{A Batch Protects before It Fills the Layer. Each sample uses 50 directions, one per action step. Dots: tested batches of both models in which every action is exact; crosses: SmolVLA batches of 12 to 15, none recovered. SmolVLA's own recipe uses 64 samples.}
  \label{fig:room}
\end{figure}

\paragraph{Why a batch does not blur like an average.}
Averaging destroys the ratio of Equation~\eqref{eq:bc-rank1}, since the layers no longer see one value, but it does not destroy the space that the inputs span.
The times of all samples lie on a known curve, so the attacker walks along this curve and picks up every point that falls into the space.
With each time it then repeats the root search, and because the search only accepts actions that fit that time, the recovered actions sort themselves by sample.
The attack ends before the layer runs out of room.
Every sample adds 50 directions, one per action step, which would fill the 720 or 1024 dimensions of the layer beyond 14 samples for SmolVLA and 20 for $\pi_0$ (Figure~\ref{fig:room}); but a row has 32 unknowns, so 32 dimensions must stay free, which allows only 13 and 19.
In practice the end comes sooner: in 24 SmolVLA batches of 12 to 15 samples, spurious roots appear at 12 and form a continuum from 13 on, and the attacker's own check rejects all 24.

\paragraph{Small batches rarely hide the actions from an attacker who holds the rest.}
We test batches of 4 and 8 and give the attacker the images, the instruction and the state of every sample, because the few dimensions of the state cannot be untangled for eight samples at once.
All actions of \emph{all} samples come out exact in 32 of 36 batches, 17 of 18 for SmolVLA and 15 of 18 for $\pi_0$, again before and after fine-tuning; in the other four, the search returns too many roots or one sample cannot be put in order.

\paragraph{Chunking is an accidental privacy defense.}
Action chunks were introduced to make robots move smoothly~\cite{zhao2023act}, yet it is the chunk that caps this attack.
With 50 steps, a sample takes 50 times the room in the gradient that a single action would, so the width that exposes one sample is used up by about a dozen of them.
The same rank argument puts SmolVLA's own recipe, with batches of 64, well beyond the limit; a client that falls back to small batches, for want of memory or data, gives this protection away.

\begin{table}[t]
  \caption{Local Steps Blur What Changes between Them: Median Error in Percent of the Range after $K$ Steps on One Frame. Small policy, trained weights, learning rate $10^{-2}$, 8 frames. Green: below 0.1\%, the limit for exact.}
  \label{tab:localsteps-small}
  \centering
  \small
  \setlength{\tabcolsep}{6pt}
  \renewcommand{\arraystretch}{1.15}
  \begin{tabular}{@{}lccccc@{}}
    \toprule
    & $K = 1$ & 2 & 5 & 10 & 20 \\
    \midrule
    State & \cellcolor{errA}$<$0.01 & \cellcolor{errA}$<$0.01 & \cellcolor{errA}$<$0.01 & \cellcolor{errA}$<$0.01 & \cellcolor{errA}$<$0.01 \\
    Image feature & \cellcolor{errA}$<$0.01 & \cellcolor{errC}0.29 & \cellcolor{errD}0.81 & \cellcolor{errE}1.16 & \cellcolor{errE}1.41 \\
    Actions & \cellcolor{errA}$<$0.01 & \cellcolor{errB}0.08 & \cellcolor{errC}0.26 & \cellcolor{errC}0.45 & \cellcolor{errD}0.69 \\
    \quad steps simulated & \cellcolor{errA}$<$0.01 & \cellcolor{errB}0.05 & \cellcolor{errC}0.19 & \cellcolor{errC}0.29 & \cellcolor{errC}0.35 \\
    \bottomrule
  \end{tabular}

  \smallskip
  {\footnotesize Image feature: relative error.}
\end{table}

\paragraph{Local steps blur only what moves.}
When a client takes several training steps before it reports, the attacker sees the sum of gradients at weights it does not know.
We study this on the small policy of Rung~1, with up to 20 steps on the same sample.
The state, once again, survives every one of them, up to the rounding of the update, because it is the same input at each step.
Table~\ref{tab:localsteps-small} shows the opposite for the image feature and the actions, which drift away as soon as the weights move between steps: after 20 steps at a learning rate of $10^{-2}$, the actions are off by 3 to 15 pixels, and by about half of that if the attacker simulates the client's steps.
The more the model changes, the more local training protects, but on a repeated sample it never covers the robot's own position.
New frames do: if every step brings one, at most 18\% of the states are still recovered after 20 steps.

\begin{takeaway}{3}
A batch protects by \emph{filling up} the gradient, not by averaging: in batches of 4 and 8, an attacker who holds everything but the actions recovers all of them in 32 of 36, and in batches of 12 to 15 in none.
Local steps on one sample protect what changes between them, and the state does not.
\end{takeaway}

\section{Rung 4: Adapters and a Token Loss}\label{sec:rung-lora}

What is left of a sample once its gradient has been squeezed through 32 directions?
The actions are tokens now, so there is no secret noise to see through, but the client trains only low-rank adapters: we put adapters of rank 32 on all linear layers of the vision-language model of $\pi_0$-FAST~\cite{pertsch2025fast}, the vision encoder included, as OpenVLA's recipe does~\cite{kim2024openvla}, and attack them freshly initialized and after one run of 1,500 training steps on the real robot's data.
A chunk of 50 actions is compressed into 13 to 80 tokens, so some chunks have fewer tokens than the adapter has directions, but most have more.

\begin{figure}[t]
  \centering
  \includegraphics[width=\columnwidth]{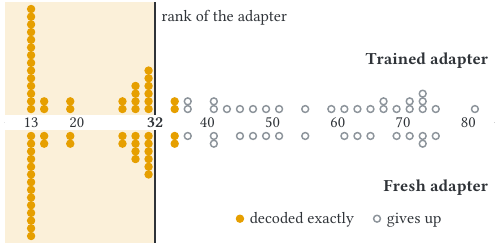}
  \caption{Adapters Protect Like a Threshold. One dot per frame, by the number of tokens in its action chunk, with the true images, instruction and state given.}
  \label{fig:threshold}
\end{figure}

\paragraph{Compression protects only what exceeds it.}
Whether a chunk can be decoded depends on its length, with a sharp edge near the adapter's rank in Figure~\ref{fig:threshold}.
If it has fewer tokens than the adapter's rank and the attacker holds the true images, state and instruction, the complete chunk is decoded \emph{exactly on every frame}, for both adapters, and the attacker's own check confirms each of them and accepts no wrong one.
Two chunks of 35 tokens are decoded as well, because their gradients effectively span fewer than 32 directions.
Longer chunks resist a decomposition position by position: even with all earlier tokens and the true length supplied, the right token comes first at only 7\% of the positions on the fresh adapter and 28\% on the trained one, and optimizing all tokens jointly remains open.
Compression thus protects like a threshold, which may matter for where tokenizers are heading, because the fewer tokens a chunk takes, the sooner it falls below the threshold.
The decoding assumes that the attacker already holds the images, the instruction and the state: with any part of this key wrong, no chunk is both decoded and confirmed, so the result marks what the gradient contains, not what a server without the key can take.

\begin{table}[t]
  \caption{Picking the True Chunk out of 40 on Rung 4: Frames of 24 on Which It Ranks First, by What the Attacker Knows}
  \label{tab:rung-lora}
  \centering
  \small
  \setlength{\tabcolsep}{5pt}
  \renewcommand{\arraystretch}{1.1}
  \begin{tabular}{@{}cccr@{\,}lr@{\,}l@{}}
    \toprule
    \multicolumn{3}{c}{The attacker's} & \multicolumn{4}{c}{Adapter} \\
    \cmidrule(r){1-3} \cmidrule(l){4-7}
    images & instruction & state & \multicolumn{2}{c}{trained} & \multicolumn{2}{c}{fresh} \\
    \midrule
    \yes & \yes & \yes & 24 & \pie{100} & 24 & \pie{100} \\
    \yes & \yes & \no & 23 & \pie{96} & 23 & \pie{96} \\
    \yes & \no & \yes & 24 & \pie{100} & 23 & \pie{96} \\
    \no{} other & \yes & \yes & 24 & \pie{100} & 23 & \pie{96} \\
    \no{} black & \yes & \yes & 22 & \pie{92} & 7 & \pie{29} \\
    \no{} black & \no & \no & \textbf{23} & \pie{96} & 6 & \pie{25} \\
    \bottomrule
  \end{tabular}
\end{table}

\paragraph{Training turns an adapter into a fingerprint.}
Decoding a chunk from nothing is the hardest question one can ask, and an attacker may be content with an easier one: \emph{is it one of these?}
Given a pool of 40 candidate motions, one of them true, it picks the one whose gradient points in the most similar direction.
Gradient inversion usually gets harder as a model trains~\cite{geiping2020inverting,balunovic2022bayesian}; here, \emph{training helps the attacker}.
On the trained adapter, it picks the true chunk on 22 to 24 of 24 frames no matter what else it knows, and still on 23 when images, instruction and state are \emph{all} wrong, where the fresh adapter is right on 6 (Table~\ref{tab:rung-lora}).
The pool is not easy, since it holds the chunks that start 1, 2, 5 and 10 steps before and after the true one, and a second pool, whose layout gives a guesser at most one chance in 16, yields at least the same counts with the trained adapter.
The model's own expectations cannot explain this, since they never succeed where the gradient fails.
A fresh adapter says less: it needs real camera images, though not the right ones.
Here, the fine-tuning that makes the policy useful also made its gradients easier to attribute, and a server that has a set of motions in mind could tell which one was used without knowing the scene.

\begin{takeaway}{4}
Adapters protect a chunk only if it has \emph{more tokens than they have directions}; shorter chunks are decoded exactly by an attacker who holds the rest of the sample.
Once trained, they let an attacker pick the true chunk out of a pool of suspects without knowing anything else about the sample.
\end{takeaway}

\section{Noise as a Defense}\label{sec:defense}

If structure is what leaks, the obvious remedy is to blur it.
We let the client clip each gradient and add Gaussian noise, as in differentially private training~\cite{abadi2016dpsgd}, and ask not whether noise helps, which it must at some strength, but \emph{what it hides first}.

\paragraph{Setting.}
We return to single gradients of SmolVLA on the real robot, the attacker's best case, and raise the noise multiplier $\sigma$ from $10^{-11}$ to 1.
The attacker holds the key, knows how the noise was added and adapts the rank it reads, but not the way it sorts the actions.
A part counts as lost once more than two of 24 frames no longer give it.

\begin{figure}[t]
  \centering
  \includegraphics[width=\columnwidth]{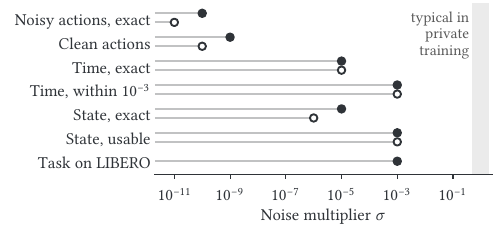}
  \caption{The Largest Noise That Each Part Survives. Filled: released weights; open: fine-tuned. Task: named on most LIBERO frames.}
  \label{fig:noise}
\end{figure}

\paragraph{The actions go first, and by far.}
Because Gaussian noise over the $d \approx 10^8$ trained parameters has a norm of about $\sigma \sqrt{d} \approx 10^4 \sigma$ times the clipping bound, $\sigma = 10^{-4}$ already makes the noise as large as the whole gradient.
The clean actions are lost by $\sigma = 10^{-8}$, to a whisper of noise ten thousand times weaker than the gradient itself, whereas the state is still usable at $\sigma = 10^{-3}$, under noise \emph{ten times stronger} than the gradient (Figure~\ref{fig:noise}).
The two differ in how much of the gradient they need.
The actions are spread over as many directions as the chunk has steps, and at the released weights the weakest of these is a median of only $9 \times 10^{-4}$ as strong as the strongest, which makes them fragile; the state sits in a single direction that all of the signal shares.
The order is the same on every single frame: the part that leaks first is also the last that noise removes.
The margin may shrink against a more patient attacker, since the actions are first lost when they can still be found but no longer be sorted: at the first noise level at which they fail, every failing frame has its actions in the wrong order, and the others stay exact.
From $\sigma = 0.1$ on, below the multipliers of about 0.5 and more that are typical of differentially private training, our attack loses nearly everything.

\paragraph{What is left is enough to name the task.}
A defender who tunes the noise until the actions are gone would therefore stop too early.
On LIBERO, the blurred state still names the right one of 40 tasks on 68\% of the frames at $\sigma = 10^{-3}$, a noise level at which the actions have long disappeared, compared with 76\% without noise.
On the real robot, the attacker's own demonstrations combined with that state still approximate the actions better than hold on all ten episodes, if only modestly.
Both attackers are simple and do not try to undo the noise, so these are lower bounds.

\begin{takeaway}{5}
Noise does not turn the leak down evenly: it removes the actions \emph{at least four orders of magnitude} before the state and the time, and the surviving state still says which task was performed.
A defense has to be judged by the part that it hides last.
\end{takeaway}

\section{Related Work}\label{sec:related}

\paragraph{Gradient inversion.}
Since DLG~\cite{zhu2019dlg} and Inverting Gradients~\cite{geiping2020inverting}, optimization-based attacks have gained priors over natural images~\cite{yin2021gradinversion,jeon2021gias,li2022ggl} and moved on to vision transformers~\cite{hatamizadeh2022gradvit,lu2022april} and text~\cite{balunovic2022lamp}.
Their reach in realistic federated learning has been questioned, as they degrade on trained weights~\cite{geiping2020inverting,balunovic2022bayesian,zhang2023i2f,du2025sok}, without labels and batch statistics~\cite{huang2021evaluating,hatamizadeh2023unsafe,wang2024outpost} and with larger batches or local steps~\cite{wei2020framework,zhu2023sme,wang2024outpost}.
Analytic attacks depend less on the weights; they separate batches at a fully connected layer~\cite{kariyappa2023cpa,dimitrov2024spear,pan2022exploring} or recover text exactly by testing its tokens~\cite{petrov2024dager}, and a malicious server can force samples apart by changing the model~\cite{fowl2022robbing,wen2022fishing,shan2025geminio}.
We carry the analytic line over to continuous labels under secret noise, where there are no tokens to test.

\paragraph{Several modalities and secret randomness.}
GI-DQA~\cite{hemo2025gidqa} reconstructs a document's image only after its text, and MMGIA~\cite{zheng2025mmgia} inverts image and text encoders separately; in a VLA, we find the images and the instruction guarding the actions.
Diffusion models share flow matching's secret noise and time.
GIDM+~\cite{huang2024gidm} optimizes both together with the image, and Meng et al.~\cite{meng2025noisegrad} invert noisy gradients with a guided diffusion model, whereas we compute the time exactly and need no prior for it.
Attacks on classifiers have combined several gradients of one sample~\cite{xu2022agic,li2023tgiasro,dimitrov2022fedavg}; we combine the rounds of flow-matching training, where the exact time says which visit to trust.

\paragraph{Embodied agents.}
Li et al.~\cite{li2024household} recover the actions, states and images of household agents from untrained DQN and REINFORCE networks, and RGIA~\cite{he2025rgia} adds a learned transition model as a prior.
Closest to our work, TRACE~\cite{bhujel2026temporal} shows that one of five discrete actions can be read off the policy head of a navigation agent with one to two million parameters, and reconstructs its observations from the ordered stream of gradients.
Our victims are hundreds of times larger, pretrained and trained by imitation, and their label is a chunk of 50 continuous actions.
Earlier privacy attacks on VLAs themselves infer membership~\cite{peng2026vlamia,luan2026vlaleaks}.

\paragraph{Defenses.}
Differentially private training~\cite{abadi2016dpsgd} and secure aggregation~\cite{bonawitz2017secagg} bound what a server learns, while several defenses that perturb gradients heuristically~\cite{sun2021soteria,scheliga2022precode,gao2021ats} do not withstand stronger attacks~\cite{balunovic2022bayesian}.
Both treat all parameters alike, while FedMVLA~\cite{liu2026fedmvla} protects a VLA's vision, language and action pathways to different degrees; the leak that we find is concentrated in a few layers of the action pathway.
Secure aggregation reveals only the sum over clients, which after one local step is the gradient of their pooled batch, so it protects only as a batch of that size would.

\section{Concluding Remarks}\label{sec:concl}

\begin{table}[t]
  \caption{What Leaks, and at What Price}
  \label{tab:summary}
  \centering
  \small
  \setlength{\tabcolsep}{4.2pt}
  \renewcommand{\arraystretch}{1.12}
  \begin{tabular}{@{}lccccc@{}}
    \toprule
    & \shortstack{Rung 1\\small\\policy} & \shortstack{Rung 2\\released\\VLAs} & \shortstack{Rung 3\\VLA\\batches} & \shortstack{Rung 3\\local\\steps} & \shortstack{Rung 4\\adapters} \\
    \midrule
    State & \sumA & \sumA & \sumN$^{\dagger}$ & \sumA & \sumN \\
    Actions & \sumA & \sumB\,\sumC$^{\ddagger}$ & \sumB & \sumC & \sumB \\
    Task & \sumN & \sumD & \sumN & \sumN & \sumN \\
    Scene & \sumD & \sumD & \sumN & \sumN & \sumN \\
    Camera image & \sumO & \sumO & \sumN & \sumN & \sumN \\
    \bottomrule
  \end{tabular}\\[2pt]
  \raggedright\footnotesize
  \mbox{\sumA{} exact from the gradient alone}\quad \mbox{\sumB{} exact, given the rest of the sample as a key}\\ \mbox{\sumC{} approximate}\quad \mbox{\sumD{} identified or located with the attacker's own demonstrations}\\ \mbox{\sumO{} not recovered}\quad \mbox{\sumN{} not tested}\quad \mbox{$^{\dagger}$given: a batch's states cannot be untangled}\\
  $^{\ddagger}$Without the key: noisy actions exact; clean ones approximate, from demonstrations, later rounds or an episode's states.
  Full precision, except for the task. Scene and task on Rung~2: SmolVLA. Local steps: one sample reused. Rung~4: chunks with fewer tokens than the rank.
\end{table}

Single-sample and small-batch gradients of a VLA do not keep a robot's demonstrations private, and how much they give away differs from one part of a demonstration to the next (Table~\ref{tab:summary}).
A demonstration comes apart along the structure of the model that learns from it.
What passes through a small trained layer as a single value, such as the state, is exposed in every model and at every stage of training that we tested.
What depends on the rest of the sample, such as the exact actions, stays locked until the attacker holds the key.
And what the attacks do not reconstruct, such as the images, can still be \emph{recognized} by an attacker who has seen the place before.

Most of the shields that a VLA seemed to bring with it (Table~\ref{tab:vla-vs-prior}) folded.
Four billion parameters and pretraining did not stand in the way, because the attack never inverts the backbone; the continuous label fell to a search for roots; the secret noise announced its own strength; and the frozen encoder kept the pixels but neither the place of the object nor the name of the task.
What held was mostly what nobody had designed as a defense: the rounding of mixed precision, which costs the attacker exactness; action chunks, which leave the attack no room beyond about a dozen samples; and adapters with fewer directions than a chunk has tokens.
Added noise holds from $\sigma = 0.1$ on, and of the many secrets in a sample, the images and the instruction keep their value as the key to the exact actions.

The evidence has limits, and they mark the questions that stay open.
Mixed precision cost the exact actions even when the search was tuned to it; the batches and the short token chunks were attacked with the rest of the sample given, and the batch limit was measured on SmolVLA only, with sizes 9 to 11 untested; the task and scene results assume an attacker with demonstrations from the same place.
The second robot is simulated, and many conditions on the real one rest on 24 frames, which separate exact from lost but do not resolve small differences.
How much the images of $\pi_0$, local steps on a VLA or a fine-tuned vision encoder leak, and what protective noise costs the policy, remains to be measured.

In federated robot learning, \emph{a privacy claim should name the part of the data that it covers}, because ``only gradients are shared'' protects the parts of a demonstration to very different degrees.
\emph{Training noise is not a defense}: randomness that belongs to the recipe, as in flow matching, should not be counted as one.
\emph{The robot's state is not harmless metadata}: the few numbers of the robot's pose leak first, survive rounding, local steps on the same sample and far more noise than the actions, and name most tasks by themselves.
\emph{Camera images deserve protection beyond their own content}, since they are at once the hardest part to recover and half of the key to the actions; a leak of the video, together with the instruction, can turn the full-precision gradient of one sample into an exact record of what the robot did.
And \emph{batches should be large}: below about a dozen samples they offer as little against an attacker who holds the rest of the sample as adapters with more directions than action tokens.

The more hopeful direction is defense: because the closed forms read the projections of the state, the time and the actions, protecting just these few layers would remove them, though not the lookups by cross-attention gradients, and may buy more privacy per unit of utility than treating all parameters alike.
Until then, a robot that shares only its gradients is still showing its hand, one card at a time.

\bibliographystyle{ACM-Reference-Format}
\bibliography{main}

\appendix
\section{Open Science}\label{app:open-science}

We release an anonymized artifact\ifnum\arxivbuild=1{} for the duration of peer review\fi{} with the code, the configurations and the results from which every number in this paper is taken: \url{https://anonymous.4open.science/r/vla-gia-artifact-E4CF/}.

\paragraph{Code.}
The artifact contains the code of every attack and evaluation: the closed forms and the decoder of Rung~1, the root search with its repair, the ordering, the instruction verification, the combination of rounds, the matching of actions to demonstrations and the task identification of Rung~2, the batch and local-step attacks of Rung~3, the token decoder and chunk identification of Rung~4, the image attacks, and the noise defense.
It also contains the scripts that fine-tune the victims, capture the gradients and draw the figures.

\paragraph{Configurations.}
Every run is described by a configuration file that fixes its frames, seeds and tolerances and states the criteria we fixed before the run; the notes on deviations from them are included, and Appendix~\ref{app:rung-flow} lists choices made after seeing private data.

\paragraph{Results.}
The artifact includes the committed evaluation outputs of every run: per-frame and per-condition rows, summaries, verdicts and the data behind the figures.

\paragraph{Not included.}
The artifact does not include datasets or model checkpoints.
The demonstrations are public LeRobot datasets~\cite{cadene2024lerobot}, among them LIBERO~\cite{liu2023libero}, and the three VLAs are publicly released models.
Our fine-tuned checkpoints and the captured gradients can be regenerated with the released code and configurations, up to the nondeterminism of GPU training.

\paragraph{Compute.}
All jobs used one NVIDIA A100 (40\,GB); the longest attacks take under ten hours per set of weights.

\section{Ethical Considerations}\label{app:ethics}

\paragraph{Data and people.}
All demonstrations we attack come from public datasets: the simulated PushT data, the SO-101 pick-and-place recordings released with LeRobot~\cite{cadene2024lerobot} and the simulated LIBERO benchmark~\cite{liu2023libero}.
We collected no new demonstrations, recruited no participants and used no data from real homes, hospitals or company sites.
The frames shown in our figures contain a robot arm and objects on a table, and no people.

\paragraph{Systems.}
We attacked only publicly released models and models that we trained or fine-tuned ourselves, all on a research computing cluster.
No deployed federated or collaborative training system was attacked, and no gradient of a real client was observed.
The attacks assume an honest-but-curious server and modify no model or protocol.

\paragraph{Dual use.}
Our attacks could be used by a curious server to learn about the demonstrations of a client in federated VLA fine-tuning.
We consider the benefit of publishing them greater than this risk: the systems that propose federated VLA fine-tuning describe it as privacy-preserving without an evaluation against inversion attacks (Section~\ref{sec:intro}), and clients and developers need to know which parts of a demonstration a shared gradient exposes before they rely on it.
The attacks need the model's weights and the client's individual gradient, which a server has by design.

\section{Settings, Metrics and Experimental Details}\label{app:details}

\subsection{The Ladder in Full}\label{app:dimensions}

Table~\ref{tab:ladder} gives every setting of every rung.

\begin{table*}[!htbp]
  \caption{The Ladder in Full, with Earlier Evaluations and Deployed Fine-Tuning for Reference. \lvE{} easier, \lvM{} in between, \lvH{} harder for the attacker; \lvR{\lvE}{\lvH}: a range}
  \label{tab:ladder}
  \centering
  \small
  \setlength{\tabcolsep}{3.5pt}
  \renewcommand{\arraystretch}{1.15}
  \newcolumntype{L}[1]{>{\raggedright\arraybackslash}p{#1}}
  \begin{tabular}{L{2.2cm}L{2.5cm}L{2.1cm}L{2.3cm}L{2.0cm}L{1.3cm}L{1.3cm}L{2.0cm}}
    \toprule
    Setting & Model and data & Loss & Trained parts & Weights & Batch size & Local steps & Attacker's data \\
    \midrule
    Earlier evaluations~\cite{zhu2019dlg,geiping2020inverting} & Image classifier & \lvE{} Cross-entropy & \lvE{} All & \lvE{} Mostly random init & \lvR{\lvE}{\lvM} 1 to small & \lvE{} 1 & \lvH{} None, or a generic image prior \\
    \textbf{Rung 1} (\S\ref{sec:rung-bc}) & Behavior cloning, ResNet-18; simulated PushT & \lvE{} Squared error & \lvE{} All & \lvR{\lvE}{\lvH} Init, early, trained & \lvE{} 1 & \lvE{} 1 & \lvR{\lvE}{\lvH} Public, small, none \\
    \textbf{Rung 2} (\S\ref{sec:rung-flow}) & SmolVLA, $\pi_0$\textsuperscript{a}; real SO-101 and simulated LIBERO & \lvH{} Flow matching & \lvH{} Action expert; VLM frozen & \lvR{\lvM}{\lvH} Released, fine-tuned & \lvE{} 1 & \lvE{} 1 & \lvR{\lvE}{\lvH} Public, or none for the closed forms \\
    \textbf{Rung 3} (\S\ref{sec:rung-batch}) & Models of rungs 1 and 2 & As rungs 1, 2 & As rungs 1, 2 & As rungs 1, 2 & \lvM{} 4--16 & \lvH{} Several, Rung 1 policy only & As rungs 1, 2; VLAs: true prefix and state given \\
    \textbf{Rung 4} (\S\ref{sec:rung-lora}) & OpenVLA recipe on $\pi_0$-FAST; SO-101 & \lvM{} Token cross-entropy & \lvM{} Adapters on all linear layers, vision included & \lvM{} Released, with a fresh or fine-tuned adapter & \lvE{} 1 & \lvE{} 1 & \lvR{\lvE}{\lvH} Pool with the true chunk (identification); none (decoding) \\
    Deployed fine-tuning & VLA, a site's own data & \lvR{\lvM}{\lvH} Tokens or flow matching & \lvR{\lvM}{\lvH} Adapters or action expert & \lvH{} Fine-tuned & \lvH{} 32--64 & \lvH{} Several & \lvE{} Public, same task \\
    \bottomrule
  \end{tabular}\\[2pt]
  \raggedright\footnotesize
  \textsuperscript{a}$\pi_0$'s images were not attacked.
\end{table*}

\subsection{Metrics and Statistical Rules}\label{app:metrics}

\paragraph{Actions, state and instruction.}
The flow-matching time is scored by its absolute error.
An instruction candidate is verified when the residual of the closed-form fit with it in the input is below $10^{-5}$; we report the frames on which the true instruction is verified and its margin over the best wrong candidate.
The instruction candidates on Rung~2 are the true instruction and 30 alternatives: object and relation swaps, paraphrases, other tasks, null instructions, shuffles and unrelated strings of equal token length.

\paragraph{Image metric.}
The object mask of a frame contains the pixels that differ from the mean training image by more than 0.1 in some color channel, and the object PSNR of a reconstruction against a frame is its PSNR over that frame's mask.
Object PSNR alone rewards featureless images, which we score as baselines: on Rung~1, a constant image in the average object color scores 16.7\,dB, against 10.2\,dB for the mean image.
The gap therefore subtracts the median object PSNR against 200 distractor frames from other episodes, each scored on its own mask.
Rung~2, where no attack comes close to the true images, uses whole-image PSNR and the encoder's feature error.

\paragraph{Statistical rules.}
For each paired comparison, we report how many frames favor the first condition, the median difference and the p-value of an exact sign test, two-sided except for contrasts fixed as one-sided before the runs: the image decoder and retrieval (Appendix~\ref{app:images}) and the task against the scene's 12 of 40 (Appendix~\ref{app:demos}).
With eight frames, all eight agreeing gives an unadjusted $p = 0.0078$.

\subsection{Iterative Additions and Design Choices}\label{app:deviations}

\paragraph{Added after an earlier result.}
With the four exceptions of Appendix~\ref{app:rung-flow}, criteria and tests were fixed before the runs they apply to, and some experiments were added because an earlier one had failed.
On Rung~2, we added the hold baseline after the 24 frames had been evaluated, the retrieval test after the image decoder had failed, the repair after the root search had failed on repeated visits of SO-101 frames and its use on LIBERO after the search had failed there, and the restarts of $\pi_0$'s ordering after a failure on a development frame, before any test frame was captured.
On Rung~4, we added the identification of chunks after position-by-position decoding had failed, the decoding of short chunks after splitting that failure by length, and the blind pool after a first pool that centered the true frame among its neighbors.
The check of what the demonstrations cover (Section~\ref{sec:rung-flow}) was made after matching had missed its target.
Appendix~\ref{app:rung-flow} lists four choices that were made after inspecting private data.

\subsection{Rung 1: Evaluation Setting}\label{app:rung-bc}

\paragraph{Task and data.}
PushT has 206 episodes with 25,650 frames at 10\,Hz; the two-dimensional states and actions are normalized by their minimum and maximum.
Episodes 0--185 are used for training and 186--205 are held out.

\paragraph{Victim.}
The encoder is a ResNet-18 trained from random initialization, with batch normalization replaced by group normalization as in Diffusion Policy~\cite{chi2023diffusionpolicy}, so $d_f = 512$; the two hidden layers have 256 units, and $D = 32$.
We train with AdamW, batch size 64 and learning rate $10^{-4}$.
At the trained weights, the training loss is 0.0007 and the validation loss 0.032.

\paragraph{Gradient matching.}
We follow Inverting Gradients~\cite{geiping2020inverting}, with cosine distance, signed Adam with learning rate 0.1 and step decay, a box constraint and total-variation weight $10^{-4}$, for 4,000 iterations from one random start shared by all conditions on a frame.
The oracle condition is repeated with total-variation weights 0 and $10^{-2}$; neither changes the outcome.
Feature matching optimizes the frame so that the encoder's output matches the recovered feature.

\paragraph{Decoder.}
The decoder maps the feature and state through a linear layer to a $6 \times 6$ grid with 256 channels and through four upsampling convolution blocks to a $96 \times 96$ frame, which it outputs as a correction to the attacker's mean auxiliary frame.
It is trained with a pixel-wise squared error that weights object pixels ten times, and selected by its object error on the attacker's own validation episodes.
The public data are the 178 training episodes that contain no captured frame (21,960 frames); the small data are the 13 held-out episodes that contain no captured frame (1,711 frames).

\subsection{Rung 1: Additional Results}\label{app:rung-bc-results}

\begin{table}[!htbp]
  \caption{Image Recovery on Rung 1 at Batch Size One: Median Gap in dB over Eight Frames (Frames Identified). A constant-color image has a gap of 0.56\,dB on training and 0.10\,dB on held-out frames and identifies none.}
  \label{tab:rung-bc-images}
  \centering
  \small
  \setlength{\tabcolsep}{3pt}
  \begin{tabular}{lcccc}
    \toprule
    & \multicolumn{3}{c}{Training frames} & Held-out \\
    \cmidrule(lr){2-4} \cmidrule(lr){5-5}
    & Init & Early & Trained & Trained \\
    \midrule
    IG, joint & 0.30 (0) & 0.06 (1) & 0.37 (2) & 0.23 (2) \\
    IG, closed form & $-0.02$ (0) & 0.21 (1) & $-0.16$ (2) & 0.63 (2) \\
    IG, oracle & 0.11 (0) & 0.26 (0) & 0.03 (1) & 0.55 (1) \\
    IG, feature matching & 0.02 (0) & $-0.21$ (0) & 0.01 (0) & $-0.05$ (0) \\
    \midrule
    Decoder, public & \textbf{12.10 (8)} & \textbf{9.75 (7)} & \textbf{12.54 (8)} & \textbf{7.88 (7)} \\
    \quad state only & 5.80 (5) & 5.86 (6) & 6.18 (5) & 6.46 (4) \\
    Decoder, small & 7.10 (6) & 5.21 (6) & 4.95 (5) & 3.11 (2) \\
    \quad state only & 3.24 (0) & 3.72 (2) & 2.80 (1) & 2.34 (1) \\
    \bottomrule
  \end{tabular}
\end{table}

\paragraph{Closed forms.}
The largest error of the chunk is $6.3 \times 10^{-8}$ of the range on the 24 training captures and $1.2 \times 10^{-7}$ on the 8 held-out ones, and that of the state $1.6 \times 10^{-8}$ on both.
The residual of each rank-one fit tells whether the closed form applies: it is at most $2.5 \times 10^{-8}$ at batch size one and at least $1.8 \times 10^{-2}$ for batches.

\paragraph{Gradient matching.}
Table~\ref{tab:rung-bc-images} gives the image results of all conditions.
Joint optimization has a median state error of 12.8 to 143.6 pixels.
The final cosine distance was 0.13 to 0.22 for the oracle and 0.09 to 0.15 for joint optimization, and it changed by only 1--7\% over the last 10\% of iterations.
Joint optimization reaches a lower gradient distance than the oracle with the wrong state and actions, so a lower gradient distance does not indicate a better reconstruction here.
In the confirmatory contrast, IG with the closed-form values and joint optimization are indistinguishable at initialization and early weights (Holm $p = 0.14$ for both); at trained weights joint optimization scores higher on all eight frames (median 0.44\,dB, Holm $p = 0.023$), but both remain below the constant-color image.
For reference, DLG's own implementation on a LeNet classifier~\cite{lecun1998lenet} at random initialization recovers 11 of 20 CIFAR-100 images~\cite{krizhevsky2009cifar} at 54\,dB or more and fails on the other 9.

\paragraph{Decoder.}
Against its state-only control, the public decoder gains a median of 5.95, 3.67 and 5.38\,dB at initialization, early and trained weights.
It scores higher than IG with the closed-form values on all eight frames at every weight state, by a median of 7.1 to 12.0\,dB (exploratory), and higher than the small decoder on all eight frames, by 3.97 to 5.52\,dB.
The small decoder beats its state-only control on seven of eight frames at each weight state (median 2.2 to 4.0\,dB, sign-test $p = 0.07$, exploratory).
The attacker could foresee the weakness of the small data: on its own validation episodes, the decoder trained on them does not beat its state-only control at trained weights (object error 0.0368 against 0.0338).
On the 8 training frames at trained weights, the public decoder's object PSNR is 13 to 23\,dB, and the block's shape is blurred on its weakest frame (Figure~\ref{fig:rung-bc-grid}, third column).
On the 8 held-out frames, two of which are consecutive frames of the dataset, the public and the small decoder each beat their state-only control on 6 of 8 ($p = 0.29$, inconclusive, exploratory).
The public decoder was trained on frames that overlap the distractors, which can only lower its identification scores.

\subsection{Rung 2: Setting Details}\label{app:rung-flow-setting}

Both models draw the time as $\tau = 0.001 + 0.999\,\beta$ with $\beta \sim \mathrm{Beta}(1.5, 1)$; SmolVLA masks the steps beyond an episode's end ($n \le H = 50$) and $\pi_0$ does not.
We fine-tune on episodes 0--39 of the SO-101 data (50 episodes, 11,939 frames, two cameras, one instruction), SmolVLA for 20,000 steps with batch size 64 and $\pi_0$ for 5,000 with batch size 32 and the same expert-only recipe, so comparisons of the two fine-tuned models are descriptive.
Of the 24 attacked frames, 8 lie near the end of an episode, where the arm hardly moves, so hold is usable on 13 of them, but on only 36\% of every fourth held-out frame (690 frames).
Their times have median 0.77 and none lies below 0.375, which the schedule gives with probability about 0.002; on fresh draws, the search fails more often at small $\tau$.
$\pi_0$ is fine-tuned on about 8 times fewer samples than SmolVLA, at a 4 times lower peak learning rate; its loss counts all 50 steps of the chunk, so its root search always looks for 50 roots.
A noisy row counts as found when a root lies within $10^{-4}$ of it in normalized units.
SmolVLA's two failures at the fine-tuned weights are 1,225 roots for rank 50 on one frame and one root short on another; 3 of its 8 training frames and 1 of $\pi_0$'s 8 are over rank.
With the oracle prefix, the median largest errors of the clean chunk are $6.7 \times 10^{-7}$ and $7.6 \times 10^{-7}$ of the range for SmolVLA (released, fine-tuned) and $2.9 \times 10^{-6}$ and $6.4 \times 10^{-7}$ for $\pi_0$.
The gradient-matching attacks on SmolVLA's images use 8 held-out frames, one per episode, and assume the oracle-prefix chunk.
They optimize pixels from noise or from the mean frame of the fine-tuning episodes, with a total-variation prior, or the connector features directly, and they match first the 9 gradient tensors we stored: the state projection, the two layers of the action-time MLP, the output projection and the gate of the expert's first MLP.

\subsection{Rung 2: Images}\label{app:images}

\paragraph{Gradient matching.}
To decide whether the gradient determines the images, we compare with blends of the truth and the mean frame.
Features as far from the truth as the mean frame's (relative error 0.65) fit the gradient better than a 95\%-true blend (0.03), and in pixels the attack from the mean frame ends 1.3\,dB below it while the attack from noise reaches 12.9\,dB against the mean frame's 22.3\,dB (first camera, released weights).
The fine-tuned gradient is about 19 times more sensitive to the images, with the same outcome (24.5\,dB against the mean frame's 25.0\,dB in Figure~\ref{fig:attack}).
The 9 stored tensors hold about 3.1M of the 100M trained parameters; in a second run that adds the 16 cross-attention gradients, with wider tuning grids, no method comes near the truth on any frame at either weight, and the attack from the mean frame again ends below it on 8 of 8.
A control that inverts the true features with the same optimizer also stays at the mean image in pixels ($-0.07$ and $-0.21$\,dB against it, per camera), so the result is about this attack, not about what the gradient determines.

\paragraph{Cross-attention span.}
The 8 cross-attention layers give 16 key and value gradients of $320 \times 320$.
In exact arithmetic, each has rank 139, for 128 image tokens, 10 instruction tokens and the state token, and its row space contains the true inputs; the float32 gradient keeps the directions whose singular values exceed $10^{-4}$ of the largest, 54 to 109 for the keys and 37 to 75 for the values.
The attacker's feature is the projector onto that subspace for each of the 16 gradients.

\paragraph{Decoder.}
The attacker's frames are every second frame of the episodes that are not evaluated, each captured with 3 draws.
The confirmatory test, on the 8 held-out episodes at the released weights with Holm correction, required the decoder to beat its state-only counterpart and a decoder fed another frame's subspace, per camera.
It beats the latter on 8 of 8 episodes on both cameras, and the former on 2 and 7 of 8 on the two cameras (one-sided $p = 0.035$ against a threshold of 0.025); at the fine-tuned weights the counts against the state-only decoder are 2 and 6 of 8.
The upper-bound control, the same decoder fed the exact span, beats the state-only decoder on 1 of 8 episodes on the first camera and 7 of 8 on the second.

\paragraph{Retrieval.}
The queries are 933 fresh frames of the attacker's 42 episodes, each matched against the attacker's frames without its own episode, and 172 fresh frames of the 8 held-out episodes; the brick is located by a color peak on the first camera, without a model.
The confirmatory test is a one-sided sign test on the mean error per episode, and holds on 42 of 42 left-out episodes (unadjusted $p = 2.3 \times 10^{-13}$; two-sided $4.5 \times 10^{-13}$) and 7 of 8 held-out ones ($p = 0.035$ at the second Holm step; two-sided 0.070, which would not pass), and the comparisons with the two rivals (29.7 and 33.2 pixels) hold on 42 of 42; the median of these means is 7.4 pixels by the gradient and 51.2 by the state, and the 30-pixel radius of the main text was chosen after the results.
The held-out scenes are those that prompted the test, so the left-out episodes are the fresh evidence; which part of the span carries the scene was not tested.
Retrieval by state, time and noisy chunk was given the exact, ordered chunk.

\paragraph{Retrieved frame as the image prefix.}
Copying the retrieved frame's own chunk is usable on 17 (released) and 18 (fine-tuned) of 24 frames, with a lower error than hold on 7 of 8 episodes ($p = 0.070$, not significant); solving for the chunk with its images as the prefix is usable on 17 and 5, with a lower error than copying on only 2 and 0 of 8 episodes.
Copying from the frame retrieved by the state is usable on 14, with a higher error on only 4 and 6 of 8 episodes, so the gradient's retrieval does not clearly help the actions.
To solve, the attacker orders the roots and solves for the chunk as in Algorithm~\ref{alg:pathway}, on the same 24 gradients, with the two images and the instruction of its nearest frame, which is right because the dataset has only one.
Our confirmatory tests compared this with other prefixes, not with copying or hold: at the released weights, the error is lower than with another held-out frame's images (6 usable) and than with the frame retrieved by the state (9 usable) on 8 of 8 episodes each (two-sided $p = 0.016$, Holm-adjusted), and at the fine-tuned weights on 8 and 7 of 8 ($p = 0.070$ for the latter), where 2 chunks are usable with either.
The median error is 4.0\% of the range at the released weights, against 3.6\% for copying and 3.3\% for hold, and the largest error in a chunk has a median of 40\%.

\subsection{Rung 2: Mixed Precision}\label{app:precision}

The projections and the expert's 16 cross-attention key and value weights are in float32, the rest of the expert and the vision-language model in bfloat16, and TF32 matrix products are on, as in LeRobot's trainer; frames and draws are those of Rung~2.
The time error is about $3 \times 10^{-8}$.
The root count allows a full chunk on 16 (released) and 21 (fine-tuned) of 24 frames, with roots off by a median of $1.0 \times 10^{-3}$ and $3.3 \times 10^{-3}$; all 16 and 12 of the 21 are usable with the true prefix (hold: 13 of 24), whether the attacker's model runs in float32 or in the victim's precision.
The exact order is recovered on 12 (float32 attacker) or 13 (same-precision attacker) of 24 frames at the released weights and on 2 of 24 at the fine-tuned ones, and single entries of usable chunks are off by up to 56\% of the range.
The attacker then picks the root tolerance for each set of weights from a grid of $10^{-8}$ to $10^{-3}$, as the value that completes the most chunks on these 24 frames, which needs no ground truth.
At the released weights no value completes more than 16, because the missing roots are never found, so the original $10^{-7}$ stays; at the fine-tuned weights, $3 \times 10^{-5}$ completes 22 instead of 21.
On 24 fresh held-out frames, captured the same way, both tolerances give the same result at both weights: 21 complete chunks, none exact, 21 (released) and 12 (fine-tuned) usable, against 11 for hold, and the state and time exact on all.

\subsection{Rung 2: Optimization Baseline}\label{app:optbaseline}

On the same 24 held-out SmolVLA frames and captured gradients, the baseline jointly optimizes the clean chunk, the noise and the time by gradient matching with the cosine distance of Inverting Gradients or the squared distance of DLG, with the true prefix, the number of valid steps and the closed-form state given; it runs Adam from 8 random starts and then L-BFGS, with learning rate and regularizer tuned on two frames of other episodes against their truth, and the run with the lowest final match is kept.
Exactness was compared with a confirmatory McNemar test (Holm-adjusted $p = 2.4 \times 10^{-7}$ at the released weights); the distances of Section~\ref{sec:rung-flow} are cosine distances, and the optimized state and the 10,000 iterations were tried on 4 frames.
The baseline's time is within $10^{-3}$ on 23 and 18 of 24 frames, its noisy chunk is off by a median of about 0.7 normalized units (about $10^{-7}$ for the closed form), and its optimized state is usable on every frame but exact on 1 and 4 of 24.
Each of the eight random starts is finished by L-BFGS, and no variant is exact on any frame.
The 50 minutes are a single-process estimate; the regularizer weight chosen lies at the edge of its grid, which by our protocol was not extended.

\subsection{Rung 2: Per-Condition Results}\label{app:rung-flow}

With a wrong prefix, the median error over the 24 frames is 7\% to 75\% of the range, and that of the naive estimate from the noisy rows 57\% to 64\%, with no usable chunk; for both models at both weights, the median is lower with another instruction (7\% to 25\%) than with the images of another episode (13\% to 46\%); black images with another instruction is the confirmatory condition, and on SmolVLA the error with a wrong prefix always exceeds hold's on 8 of 8 episodes.
Four choices were made after inspecting private data:
(i) the root-acceptance residual ($10^{-7}$), set after looking at the residuals of true roots in two of the three released-weight batches of 8;
(ii) the two-stage instruction verification, revised after a pilot on four frames, one of which is also a main-run frame, in which the single-stage test failed on one frame;
(iii) the verification threshold ($10^{-5}$), fixed from the true-prefix residuals of a preliminary run on four held-out frames; and
(iv) the adaptive root search, introduced after the planned single-round run and designed on one released-weight batch of 8.
One criterion fixed in advance failed: at batch size 8, the roots are located to $1.2$ to $2.1 \times 10^{-4}$ rather than the stated $10^{-4}$, so we do not claim the noisy chunks of batches as exact.
Under the single-round search, 20 of 24 fine-tuned held-out frames had complete roots, exact clean chunks and a verified instruction; 2 of 3 released and 1 of 3 fine-tuned batches of 8 were exact.

\paragraph{Instruction with another frame's images.}
On $\pi_0$ a wrong prefix also breaks the ordering, which is right on at most 7 of 24 frames.
For $\pi_0$ at the released weights, the margin is $3.7 \times 10^4$.
For the fine-tuned $\pi_0$, the residual floor that the verification threshold assumes exceeded the bound we had set on 17 of 24 frames, so we report the threshold as not calibrated.
With another frame's images, the true instruction scores best on 5 of 24 frames (released) and 1 of 24 (fine-tuned) for SmolVLA, and on 1 and 0 of 24 for $\pi_0$.
For SmolVLA at the released weights, its score still worsens more under word shuffles than any unrelated instruction's on 8 of 8 episodes, so the gradient carries information about the instruction beyond the images; this test is incomplete for the fine-tuned SmolVLA and fails for $\pi_0$ at either weight (1 and 3 of 8 episodes), a descriptive difference.
With the true images, the true instruction beats every group of alternatives, such as object swaps and paraphrases, on every frame that could be ranked, for both models at both weights (24 of 24, and 23 of 23 for the fine-tuned SmolVLA, one of them a root short and so not verified).

\subsection{Rung 2: Across Rounds}\label{app:rounds}

\paragraph{Simulation.}
Every visit draws a fresh time from the training schedule and fresh noise, and the weights are the same at every visit; counts are means over 200 draws of the 17 visits per frame, judged in the attacker's order, and the larger set is every fourth frame of the held-out episodes (690 frames, 20 draws).
The client's data are taken to be all 50 episodes, the worst case for frames that share a state.
On the larger set, hold's median error is 11.4\%, and those of the lowest-$\tau$ visit among 8 are 4.2\% (SmolVLA) and 3.8\% ($\pi_0$); of the 439 frames on which hold is not usable, this visit is usable on 217 and 215, and at 4 visits its error is below hold's on only 3 and 6 of 10 episodes.
On the 24 frames, one visit gives about 2 usable frames and the lowest-$\tau$ visit among 17 gives 18.4 and 18.5 on average, and no chunk is exact at any number of visits.
The weighted mean of all visits would give 22.3 and 22.0 usable frames with the true correspondence and order of the rows, against 15.0 and 15.6 with the attacker's, so it loses to alignment and ordering.

\paragraph{Real gradients.}
Algorithm~\ref{alg:pathway}'s root search returns a wrong root count on 10 of 192 SmolVLA gradients at the released weights, 9 of them their frame's lowest-$\tau$ visit, and on 79 of 192 at the fine-tuned ones, which leaves 9 and 0 usable frames.
With the repair below, the lowest-$\tau$ visit among 8 is usable on 15 (released) and 14 (fine-tuned) of 24 frames for SmolVLA and on 14 and 15 for $\pi_0$, and agrees with its simulation on 24 and 23 and on 23 and 24 frames; the agreement we had required concerned the weighted mean.
Its error is below hold's on 12 and 11 and on 11 and 12 of 24 frames, and of the 11 frames on which hold is not usable, it is usable on 4.

\paragraph{Repair of the root search.}
The joint fit of Section~\ref{sec:attack-roots} matches the weight and bias gradients of both layers of the action-time MLP by Levenberg--Marquardt and is used only where the root count is wrong. Our first rule accepted it if each of its four relative residuals was at most twice the largest over the gradients with a right root count.
At SmolVLA's fine-tuned weights every fit is accepted, because 8 of the 113 gradients with a right root count have wrong roots, which raises the thresholds by four to five orders of magnitude.
For $\pi_0$ we therefore fixed, before any of its gradients, a threshold of three times the median instead; it rejected 2 wrong fits and, at the released weights, 2 right ones, on the two frames that still disagree with the simulation.
At SmolVLA's released weights, the fit recovers 9 of the 10 failed gradients and rejects the wrong tenth; at the fine-tuned weights, 14 of 79 accepted fits are not within $10^{-4}$ of the truth, though 11 of these are within $2.1 \times 10^{-4}$.
On $\pi_0$, all 15 accepted fits are right, and the agreement with the simulation that we had required for the weighted mean, on 22 of 24 frames, fails without the repair (18 and 17) and holds with it (22 and 24).

\paragraph{Linking and future states.}
A frame is linked to another when their recovered states agree to $10^{-6}$ of the range, and for SmolVLA also their root counts; 1,890 (SmolVLA) and 2,862 ($\pi_0$) of the 11,939 frames have such a partner, as at the rest poses that start and end an episode, and 813 and 1,413 of these have one whose actions differ.
Actions from the states that follow assume that an episode's frames are linked and ordered, which we gave the attacker and which the collisions show it cannot always do; the states are taken as exact, the follower arm's state trails the leader's action by 4 frames, and the map per joint is fitted on the fine-tuning episodes. On the 24 frames, all chunks are usable (median error 0.3\%), also with a quarter of the frames, 23.2 with a tenth, and none is exact.
Without the order, chaining each state to its nearest neighbors and orienting the paths by the motion of the attacker's fine-tuning episodes keeps 48\% of the 690 frames usable (mean of 50 shuffles), against 46\% (SmolVLA) and 43\% ($\pi_0$) for the median chunk of the 10 nearest training frames, which differ because SmolVLA's loss skips the padded steps after an episode ends; the next frame's direction is right on only 54\%.

\subsection{Rung 2: The Attacker's Demonstrations}\label{app:demos}

\paragraph{Matching.}
The kernel $k_j$ of Section~\ref{sec:attack-nokey} is as wide as the states' typical change between neighboring frames.
In Equation~\eqref{eq:matching}, all roots found are used, weighted by rank over count when there are more than the rank.
The rivals without rows are the mean chunk under the kernel alone and the median chunk of the 10 nearest states.
The estimator was chosen on simulated draws of episodes 0--39, where 88\% of the frames were usable; ordering all recovered states into trajectories reached 47--49\% there and was dropped.

\paragraph{Matching on SO-101.}
The 273 frames are every tenth of episodes 40--49, without the 24 frames of Rung~2, and the attacker holds every second frame of episodes 0--39, on which the fine-tuned weights were trained.
Table~\ref{tab:matching} gives every set of weights.
The tests compare, per episode, the mean logarithm of the error, with errors below 1\% of the range set to 1\%, because otherwise frames at rest, where a copied chunk can be exact, decide the mean; without this floor, matching is below hold and the kernel on 10 of 10 episodes at the released and the final weights, and below the nearest states on 8 and 9.
The floor and the number of neighbors were chosen on training episodes with matching's results there in view.
With 3, 5, 10 and 20 episodes, matching is usable on 118, 124, 128 and 138 frames at the released weights, and the nearest states on 96, 102, 108 and 118.
Linking the visits of a frame at the five sets of weights by the state adds little: 151, 152, 150, 152 and 159 usable frames with 1 to 5 visits, with no wrong link.
In the check of what the demonstrations cover, the nine added episodes are 23\% of the attacker's frames and supply 77\% of the ten nearest states; what sets them apart was not measured.

\begin{table}[!htbp]
  \caption{Matching on 273 SO-101 Frames: Usable (of the 171 on Which Hold Is Not), Median Error, Episodes of 10 below the 10 Nearest States, Frames with a Right; Too High Root Count. Mixed precision unless marked; confirmatory rows in bold.}
  \label{tab:matching}
  \centering
  \small
  \setlength{\tabcolsep}{3.5pt}
  \begin{tabular}{lcccc}
    \toprule
    SmolVLA weights & Usable & Error & Episodes & Roots \\
    \midrule
    \textbf{Released} & 146 (69) & 4.5\% & 10 & 222; 16 \\
    5,000 steps & 139 (63) & 4.8\% & 8 & 192; 24 \\
    10,000 steps & 139 (62) & 4.7\% & 9 & 177; 67 \\
    15,000 steps & 138 (62) & 4.7\% & 10 & 182; 84 \\
    \textbf{20,000 steps} & 151 (74) & 4.3\% & 10 & 180; 88 \\
    Released, float32 & 145 (68) & 4.5\% & 10 & 256; 17 \\
    20,000 steps, float32 & 151 (74) & 4.3\% & 10 & 184; 86 \\
    \midrule
    Hold & 102 (0) & 11.2\% & & \\
    Kernel on the state & 118 (49) & 6.2\% & & \\
    Nearest state's chunk & 116 (52) & 6.6\% & & \\
    10 nearest states & 123 (52) & 6.2\% & & \\
    \bottomrule
  \end{tabular}
\end{table}

\begin{table}[!htbp]
  \caption{One Gradient on LIBERO in Full: Frames of 280 (Clean Chunk: of 40). F32: float32; Mix.: mixed precision; n.r.: not run; true rows: all within $10^{-4}$; ---: no new test (same states). $^{*}$With restarts; 21 without.}
  \label{tab:libero}
  \centering
  \small
  \setlength{\tabcolsep}{3pt}
  \begin{tabular}{lccccc}
    \toprule
    & \multicolumn{2}{c}{SmolVLA, rel.} & \multicolumn{2}{c}{SmolVLA, FT} & $\pi_0$, rel. \\
    \cmidrule(lr){2-3} \cmidrule(lr){4-5} \cmidrule(lr){6-6}
    Recovered part & F32 & Mix. & F32 & Mix. & F32 \\
    \midrule
    State and time, exact & 280 & 280 & 280 & 280 & 280 \\
    Noisy chunk, right root count & 270 & 203 & 96 & 87 & 269 \\
    \quad true rows, with the repair & n.r. & n.r. & 271 & n.r. & n.r. \\
    Clean chunk exact, oracle & 38 & n.r. & 13 & n.r. & 36$^{*}$ \\
    \quad with the repair & n.r. & n.r. & 40 & n.r. & n.r. \\
    Task among 40, from the state & 214 & 214 & 228 & 228 & --- \\
    \quad state and noisy rows & 219 & 220 & 216 & 214 & --- \\
    \quad cross-attention gradients & n.r. & 274 & n.r. & n.r. & n.r. \\
    \bottomrule
  \end{tabular}
\end{table}

\paragraph{LIBERO}
Table~\ref{tab:libero} gives all counts.
The dataset has 1,693 episodes and 273,465 frames at 10\,Hz, in four suites of ten instructions.
The attacker holds the first 20 episodes of every instruction, and the test frames are one random frame of each of the 23rd to 29th; the two episodes between served for development.
SmolVLA is fine-tuned on the attacker's episodes with the recipe used on SO-101 (training loss from 1.63 to 0.17) and then attacked on another frame of each test episode.
In closed loop, with LeRobot's LIBERO evaluation and 50 episodes per instruction from the benchmark's fixed initial states, it succeeds on 64.8\% (spatial), 69.4\% (object), 67.8\% (goal) and 42.4\% (long) of the episodes, 1,222 of 2,000 in all; the simulator versions differ from those that recorded the demonstrations, so we compare with no published number.
$\pi_0$ is attacked on the first 280 frames with new draws.
We had required the state and time to be exact on 95\% of the frames, a right root count on 80\% of the 40 frames attacked with the oracle prefix, and an exact chunk on 90\% of those.
All three hold for both models at the released weights, for $\pi_0$ only with the restarts below; at the fine-tuned weights, the second fails for the search alone.
Except where the repair below was run, the noisy chunk is judged by its root count only, not against the true rows.
At SmolVLA's released weights, 10 frames have too many roots in float32, and in mixed precision 10 have too many and 67 too few; for $\pi_0$, 11 have too many, all at $\tau < 0.15$.

\paragraph{Root search after fine-tuning.}
With the search settings of SO-101, 184 of 280 frames have too many roots in float32, a median of about 960 more than the rank, and none too few; in mixed precision, 184 have too many and 9 too few.
Full chunks are hit hardest: the count is right on 33 of 179 frames with 50 valid steps and on 63 of the 101 shorter ones, and the clean chunk is exact on 4 of 30 and 9 of 10.
So are small times: the count is right on 0 of 18 frames with $\tau < 0.2$, 2 of 46 up to 0.4, 13 of 51 up to 0.6, 26 of 75 up to 0.8 and 55 of 90 above.
The surplus roots need not come from the new weights alone, since frames and draws differ too.

\paragraph{Repair after fine-tuning.}
The joint fit of Appendix~\ref{app:rounds}, with the settings and the acceptance rule fixed for $\pi_0$, was run in float32 on the 184 frames with too many roots, captured again.
All 184 fits, of 7\,s in the median, are accepted and right, at every $\tau$ and chunk length, with every row within $5.2 \times 10^{-5}$ of the truth; on 89 frames, at least one true row had no root within $10^{-3}$ before the fit.
The 96 frames with a right count were left as they were: their rows are right within $10^{-4}$ on 87 and within $10^{-3}$ on 94, and off by $1.4 \times 10^{-3}$ and 5.9 on the other two, which makes 271 and 278 of all 280.
The repair was not run in mixed precision, at the released weights or for $\pi_0$ on LIBERO, and the task and action results below use the search alone.

\paragraph{Restarts of $\pi_0$'s ordering.}
When the order found fails the attacker's check, a residual of at most $10^{-5}$ at every position, the alternation restarts from a random order of the rows, at most 10 times with at most 25 iterations each.
On 40 development frames with a right root count, this raised the exact chunks from 21 to 40; on the 38 test frames, from 21 to 36, which the check accepts, while it rejects the other two, whose chunks are wrong.
The results of $\pi_0$ on SO-101, batches included, do not use restarts.

\paragraph{Actions.}
The action and task counts on LIBERO given here are in mixed precision; those in float32, not run for the cross-attention gradients, differ by at most two frames.
At SmolVLA's released weights, matching is usable on 207 of 280 frames (median error 3.4\%), the 10 nearest states on 217 (3.3\%) and no motion on 54 (7.4\%), as development had led us to expect; at the fine-tuned weights, the counts are 204, 224 and 56.

\paragraph{Task from the state.}
The classifier, a forest of extremely randomized trees~\cite{geurts2006extratrees} trained on the attacker's states, was the best tried in development.
At the released weights, the true instruction is among its first five on 275 frames, and its 214 right frames compare with the 12 of 40 that knowing the scene would give at $p = 2.5 \times 10^{-57}$ (Holm-adjusted).
It names the right suite on 267 frames; a kernel on the state gives 190 right instructions and a vote of the 20 nearest states 181.
The noisy rows enter through the weights of matching, and were tested on the 96 frames in the first third of their episode, where development had shown a gain (21 to 6 discordant frames, $p = 0.006$; as the larger of the two confirmatory $p$-values, Holm leaves it unchanged); over all frames they do not add (37 to 31, $p = 0.54$), and on the object suite they hurt (Table~\ref{tab:libero-suites}).
At the fine-tuned weights, where the state alone is no new test, the rows add nothing early (10 to 10 discordant) and give 214 against the state's 228 over all frames ($p = 0.09$).
We did not show that the attacker knows which frames are early.
With 2 and 5 gradients of one client that repeats a task, resampled from the test frames, the state is right on 92\% and 98\%, and with the rows on 86\% and 93\%.

\paragraph{Task from the cross-attention gradients.}
The features and the distance are those of the retrieval in Appendix~\ref{app:images}, over 3,200 frames of the attacker's 800 episodes with their images and instructions, two draws each, and one neighbor, as chosen on 240 development queries.
Against the state, 63 to 3 discordant frames favor retrieval; the true instruction is among the first five on 279.
All six errors are in the goal suite, the only one whose ten tasks share one scene and its objects, and there retrieval does no better than the state with the noisy rows.
With the text swapped on that suite, the original task is named more often than the swapped one ($p = 2.7 \times 10^{-5}$).
The test frames had been used once before, for the state.
A check made after the result found no test episode that repeats the actions of one of the attacker's.

\begin{table}[!htbp]
  \caption{Task Identified among 40 on LIBERO, by Suite (SmolVLA, Released Weights, Mixed Precision)}
  \label{tab:libero-suites}
  \centering
  \small
  \setlength{\tabcolsep}{3.5pt}
  \begin{tabular}{lccc}
    \toprule
    Frames & State & With noisy rows & Cross-attention \\
    \midrule
    All (280) & 214 & 220 & 274 \\
    Long (70) & 60 & 63 & 70 \\
    Goal (70) & 54 & 64 & 64 \\
    Object (70) & 51 & 38 & 70 \\
    Spatial (70) & 49 & 55 & 70 \\
    First third of episode (96) & 66 & 81 & 93 \\
    \bottomrule
  \end{tabular}
\end{table}

\subsection{Rung 3: Local Steps}\label{app:localsteps}

\paragraph{Method.}
The attacker forms the mean pseudo-gradient $-\Delta / (\eta K)$ from the update $\Delta$ after $K$ steps with learning rate $\eta$.
For one sample reused at every step, the ratio of Equation~\eqref{eq:bc-rank1} still returns the exact state, but the feature it returns is a weighted mean along the client's trajectory, and the head's bias gradient averages the errors of $K$ different predictions; for $K > 1$, a refinement holds the feature and the state at their closed-form values and solves for the chunk by Newton's method, so that $K$ simulated SGD steps of the later layers reproduce the update of the head's bias, without modeling the encoder's drift.
The residual of the rank-one fit at the first layer tells a one-sample update from a batch, and a candidate frame was in the client's data if its first-layer input lies in the row space of the update.
For several samples, a unit of the first layer that only one sample activates gives that sample's input by the same ratio, as in the analysis of neuron exclusivity~\cite{pan2022exploring}.

\paragraph{Batches on the VLAs.}
The limits of 14 and 20 samples are the width of the layer, 720 and 1024, divided by the 50 steps of a chunk, and those of 13 and 19 leave the 32 unknowns of a row at least as many equations.
To test the edge, we cut 45 held-out SmolVLA frames with full chunks into three disjoint sets of 15 and took nested batches of the first 12, 13, 14 and 15 of each; all 12 were captured at both weights and attacked with the search of the main batches, with up to 8 instead of 4 rounds.
The gradient's rank is 50 per sample in every batch of up to 14 except one fine-tuned batch of 13, where it reads 719, and 718 or 719 of 720 at 15.
At 12, most recovered times yield exactly 50 roots, but 2 to 6 of 12 times per batch yield spurious ones as well, up to 189 at the released and 4,081 at the fine-tuned weights; from 13 on, most times yield hundreds to all 4,096 converged starts as distinct roots, and from 14 on every time yields all of them.
Every one of the 24 batches exceeds its rank and is rejected, none is exact, and none is accepted falsely; batches of 9 to 11 samples were not run.
For $\pi_0$, the captured batch gradient is the mean of per-sample gradients, which differs from a joint gradient by up to $1.1 \times 10^{-5}$ relative error.
SmolVLA's failed batch of 8 at the fine-tuned weights yields 380 roots for rank 362 and is skipped.
In every batch, the gradient's rank equals the number of valid action steps.
Of $\pi_0$'s three failed batches, one is over rank (414 roots for rank 400), and in the other two the order of one sample is not recovered, which we do not attribute to the bidirectional action block.
The roots of a batch have median per-sample errors of $8 \times 10^{-6}$ to $5 \times 10^{-4}$ in normalized units.

\paragraph{Batches on Rung 1.}
The batches of 4 and 16 training frames each contain the frame of the corresponding batch-size-one capture.
The residual of the rank-one fit is $2.2$ to $2.5 \times 10^{-8}$ at batch size one and $1.8 \times 10^{-2}$ to $0.54$ at batch sizes 4 and 16, at every weight state.
Exclusive units recover the exact state and feature of 22\%, 72\% (69\% for the feature) and 78\% of the samples in batches of 4 at initialization, early and trained weights, where 25\%, 66\% and 78\% of the samples have at least two such units, and of 1\% to 9\% in batches of 16; every action chunk of a batch is exact in at most 2 of 8 batches of 4 and in none of 16.
Inverting Gradients has median gaps of $-0.12$ to $0.21$\,dB at these batch sizes, below the constant-color baselines of 0.33 and 0.47\,dB at batch sizes 4 and 16.

\paragraph{Setting.}
For local steps, the client starts from the Rung~1 checkpoints at initialization, early and trained, and runs $K = 1$, 2, 5, 10 or 20 steps of plain SGD, without momentum or weight decay, with learning rate $10^{-3}$, $10^{-2}$ or $10^{-1}$ and $B \in \{1, 4, 16\}$, either reusing one batch (\emph{fixed}) or drawing a new one at every step (\emph{fresh}); 8 batches per cell, 1,944 captures in all.
Errors are reported for the float32 update the client sends and, to separate the drift of the client's trajectory from rounding, for the same estimator applied to the update computed in float64; the action range is about 486 pixels, so $10^{-3}$ of it is about 0.5 pixels.
We do not interpret the 34 cells in which the client's loss rose.

\begin{figure*}[!htbp]
  \centering
  \includegraphics[width=\textwidth]{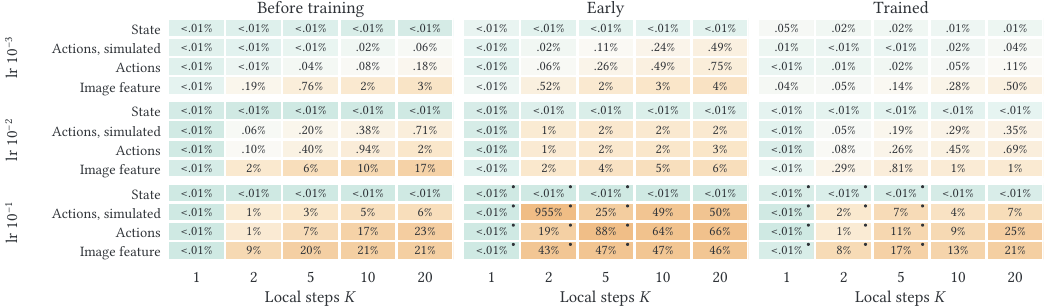}
  \caption{Local Steps on the Rung 1 Policy. Median error over 8 frames after $K$ SGD steps on one reused frame, in percent of the range (feature: relative). Green: exact (below 0.1\%); \emph{simulated}: the refinement that simulates the client's steps; dots: the client's own loss rose.}
  \label{fig:localsteps}
\end{figure*}

\paragraph{Results.}
When one frame is reused, the closed-form state on the float32 update is off by at most $1.5 \times 10^{-3}$ of the range (0.7 pixels), which is the rounding of the update itself.
The feature and the closed-form chunk are exact to rounding only at $K = 1$ and drift with $K$, although at learning rate $10^{-3}$ the chunk can stay within $10^{-3}$ of the range for several steps (Figure~\ref{fig:localsteps}): at $K = 20$, the median feature error is 0.5--4\% at learning rate $10^{-3}$, 1.4--17\% at $10^{-2}$ and 21--46\% at $10^{-1}$, and the median action error at $10^{-2}$ is 11, 15 and 3.3 pixels at initialization, early and trained weights.
The refinement lowers this to 3.5, 8.3 and 1.7 pixels, although Newton's method did not converge on 2 of the 8 captures at initialization, and is better on all 8 captures in 17 of the 36 cells with $K > 1$, but it is never exact to rounding, and at learning rate $10^{-1}$ and early weights, where the client's loss rose, it can land on a far solution.

\paragraph{Detection and membership.}
The rank-one residual separates a one-sample update from a batch at $K = 1$ and, for $K > 1$, wherever the weights drift little: at every $K$ with learning rate $10^{-3}$, and at trained weights with $10^{-2}$.
The update also tells which frames were used.
After one step, every frame of the client's batch lies closer to the row space of the update than every other frame we tried, neighbors only 0.3\,s away included, in all 8 batches of every setting.
At trained weights, this still holds after 20 steps at learning rates up to $10^{-2}$; earlier in training, it fades as the steps add up, and it also fades when every step brings new frames.
The client's frames had also trained the global model, which may make the test easier than for frames never seen.
Membership at initialization and early weights weakens to 1 of 8 batches in the weakest cell we read; adaptive optimizers, consecutive frames of one client and images at $K > 1$ remain untested.

\subsection{Rung 4: Further Details}\label{app:rung-lora-setting}

\paragraph{Short targets.}
The attacker counts as the rank the singular values above $10^{-6}$ of the largest and abstains when the 32nd is above $10^{-4}$ of it; otherwise it takes the top 31 left singular vectors of each of the five adapters as the observed span.
At each position, a candidate's score is the part of its output gradient that lies outside this span, the largest over the five adapters; the block's three start tokens are fixed by the format, and the block ends when the end-of-block token has the smallest score.
With the true earlier tokens, the true code has the smallest score at all 368 code positions of both adapters, with the best wrong code's score at least 191 times larger.
The 24 short-target frames, drawn from the held-out episodes by a rule fixed before their capture, exclude the frames of Rung~2 and lie at least 10 frames apart.
With a wrong prefix, the fresh adapter's decodes run to the length limit without ending, and the fine-tuned adapter's mostly end at a wrong length; one fine-tuned block came out exact with another frame's images but failed the check.
On the earlier frames with 32 or more targets, the attacker abstains on 16 of 18 (fresh) and 24 of 26 (fine-tuned, including training frames); the two others have 35 targets and a numerical rank of 31 (fresh) or 26 and 27 (fine-tuned), and are decoded exactly.

\paragraph{Long targets.}
The rates of Section~\ref{sec:rung-lora} are taken over the held-out frames with 32 or more targets; of all 24, 6 have fewer than 32 targets; over all 24 the rates are 7.2\% and 30.3\%, and at the fine-tuned positions where the model's own prediction is wrong the rate is 23\%.
The decoder subtracts the contributions of the positions decoded so far from $n \bar g$ and scores each of the 2,048 FAST codes at the next position by the remaining residual; it searches over $n$ in a window around an estimate from the block's three known start tokens.
The failure is not numerical: recomputing the gradient from the true prefix and tokens reproduces the observed one to $3 \times 10^{-6}$ relative error, and the per-position decomposition reproduces it to $8 \times 10^{-5}$, above the $10^{-5}$ we had required in a preliminary run but far below the differences between the codes' scores.
The estimate of $n$ is 35--51\% low on the fresh adapter and near zero or negative on the fine-tuned one, where no cause was tested.

\paragraph{Identification pools.}
With the fine-tuned adapter and a wrong prefix, the gradient of the last layer's adapters alone identifies the chunk on the blind pool on 21 to 24 frames; that of the vision encoder's adapters alone does so on 24 with another instruction, but on only 0 to 10 with wrong images or state (fresh adapter: 2 to 22 and 1 to 12).
The first pool contains, for each held-out frame, the true chunk, its neighbors $\pm 1$, $\pm 2$, $\pm 5$ and $\pm 10$ steps away in the same episode, the other 23 held-out frames and 8 frames of training episodes.
The blind pool contains 10 windows of 4 frames with offsets 0, 1, 3 and 8, one in each of the 8 held-out episodes and two in training episodes, anchored by the same rule as the attacked frames at a random position.
A rule that sees only the layout picks the true window with probability at most $1/8$ and the frame within it with at most $1/2$, hence $1/16$; the fine-tuned counts are at least those of the first pool in every condition, so they do not depend on its layout.
On 4 frames of the first pool and 3 of the blind pool, another candidate has the same token block as the true chunk and is counted as the truth.
Sign tests on discordant frames are Holm-adjusted over the five wrong-prefix conditions, and where no baseline is informative (the fresh adapter without the true state), the test is against the chance level.
On the first pool, the true chunk ranks first on 24, 23, 24, 23, 21 and 21 frames (fine-tuned) and 24, 23, 24, 23, 6 and 6 (fresh), in the order of Table~\ref{tab:rung-lora}, and the fresh adapter's picks with black images are not attributable to the gradient.
On the first pool, the true chunk scores above both neighbors one step away on 19 or 20 of 20 frames and two steps away on all 21, the fresh adapter with black images excluded.
Against the baseline that picks a chunk by the state alone, the gradient of the fine-tuned adapter is right on 13 or 14 frames where the baseline is wrong, and wrong on 0 or 1 where it is right.
The fine-tuned adapter was trained with OpenVLA's optimizer settings (training loss from 5.58 to 3.36); there is one fine-tune, one seed and one rank, and OpenVLA's own 7 tokens per step were not tested.

\subsection{Clipped Gaussian Noise}\label{app:defense}

\paragraph{Defense.}
At batch size one, the client shares $c\,g + \sigma C z$ with $c = \min(1, C/\lVert g \rVert)$, where $\lVert g \rVert$ is the norm over all 99.9M trained parameters and $z \sim \mathcal{N}(0, I)$.
$C$ is the median of $\lVert g \rVert$ over the 24 held-out frames, separately for each set of weights (20.29 and 8.31); the norms range from 5.5 to 48.4 (released) and from 1.2 to 32.3 (fine-tuned), and 12 of 24 frames are clipped at each.
Noise is drawn on the 9 tensors the attack reads, with one draw per frame for every $\sigma$.
We report the relative noise $\rho = \lVert \sigma C z \rVert / \lVert c\,g \rVert$ over the tensors a quantity is read from; over the whole gradient, $\rho \approx 1$ at $\sigma = 10^{-4}$.

\paragraph{Attacker.}
The attacker also knows the state dimension and the chunk length.
It reads the state by a rank-one total-least-squares fit and the time by a scan along the curve $\phi(\tau)$; it counts as the rank the singular values of the action-time MLP's gradient above the largest expected from noise, and takes that many lowest-residual roots, so its root count never exceeds the rank.
At $\sigma = 0$, the attack reproduces the Rung~2 counts on every frame.
Clipping alone leaves the state, the time, the noisy chunk and the retrieval intact, since they are read from ratios and row spaces; an attacker that does not know its factor recovers the clean actions exactly on none of the 12 clipped frames, but usably on 8 and 9 (hold: 3 and 4).

\paragraph{Break points.}
Figure~\ref{fig:noise} gives the largest $\sigma$ at which each quantity holds, and it fails at the next decade.
There, $\rho$ is 0.28 (released) and 0.013 (fine-tuned) for the exact state and 28 and 13 for the usable one, 0.66 and 0.80 for the exact time and 66 and 80 for the time within $10^{-3}$, and at most $1.9 \times 10^{-4}$ for the actions, noisy or clean.
The noisy chunk fails its $10^{-4}$ match about one decade before the actions, because its roots move slightly before the ordering fails; at the first failing $\sigma$, 10 (released) and 6 (fine-tuned) frames fail.

\begin{table}[!htbp]
  \caption{Demonstrations under Noise: LIBERO Task First; in First Five (of 280); SO-101 Usable Frames (of 273), Matching and 10 Nearest States (Hold: 102)}
  \label{tab:noise-demos}
  \centering
  \small
  \setlength{\tabcolsep}{3pt}
  \begin{tabular}{lccccc}
    \toprule
    & LIBERO & \multicolumn{2}{c}{SO-101, released} & \multicolumn{2}{c}{SO-101, fine-tuned} \\
    \cmidrule(lr){3-4} \cmidrule(lr){5-6}
    $\sigma$ & Task & Match. & States & Match. & States \\
    \midrule
    None & 214; 275 & 145 & 123 & 151 & 123 \\
    $10^{-6}$ & 214; 275 & 137 & 123 & 128 & 123 \\
    $10^{-5}$ & 211; 274 & 138 & 123 & 131 & 123 \\
    $10^{-4}$ & 211; 275 & 130 & 123 & 128 & 125 \\
    $10^{-3}$ & 189; 263 & 129 & 127 & 132 & 124 \\
    $10^{-2}$ & 24; 64 & 27 & 27 & 74 & 72 \\
    $0.1$ & 8; 36 & \multicolumn{4}{c}{not run} \\
    $1$ & 7; 36 & \multicolumn{4}{c}{not run} \\
    \bottomrule
  \end{tabular}
\end{table}

\paragraph{Attacker with demonstrations.}
Table~\ref{tab:noise-demos} gives the float32 results; no estimator is adapted to the noise.
$C$ is the median gradient norm of 40 frames that are not attacked: on LIBERO, frames of the attacker's episodes (31.3; 127 of 280 attacked frames are clipped), and on SO-101, one from each fine-tuning episode (17.5 released and 0.95 fine-tuned; 202 and 270 of 273).
On LIBERO, at least half of the tasks are right, and more than the scene explains, up to $\sigma = 10^{-3}$ (Bonferroni-adjusted $p = 2.6 \times 10^{-37}$), the reach of our attack rather than a safe noise level.
On SO-101, the tests against hold (with the exact state) were stated for $\sigma = 10^{-6}$ and $10^{-4}$ ($p = 0.008$ each); those of the noisy rows against the nearest states, at $10^{-6}$, do not hold (0.69 and 0.75; all Holm-adjusted).

\clearpage

\end{document}